\documentclass[%
	reprint,
	superscriptaddress,
	amsmath,amssymb,amsfonts,
	aps,
	pra,
]{revtex4-2}

\usepackage[utf8]{inputenc}
\usepackage[T1]{fontenc}
\usepackage{lmodern}
\usepackage[english]{babel}
\usepackage[autostyle=true]{csquotes}

\usepackage[dvipsnames]{xcolor}
\usepackage{graphicx}
\graphicspath{{figures/}}

\usepackage{tikz}
\usepackage{tikz-cd}
\usepackage[normalem]{ulem}
\usepackage{mhchem}
\usetikzlibrary{%
  matrix,%
  calc,%
  arrows,%
  positioning,%
  arrows.meta,%
  fit%
}
\usetikzlibrary{quantikz2} 

\usepackage{amssymb,amsmath}

\usepackage{bm}
\usepackage{mathtools}
\usepackage{braket}

\usepackage{xspace}
\usepackage{extdash}
\usepackage{mleftright}
\mleftright

\usepackage{hyperref}
\hypersetup{
}

\usepackage[
	capitalise,
]{cleveref}

\usepackage{acro}
\acsetup{%
	first-style=long-short,
}

\usepackage{url}

\definecolor{mypurple}{rgb}{0.49,0.18,0.56}
\definecolor{mygold}{rgb}{0.93,0.49,0.13}
\definecolor{mygreen}{rgb}{0,0.5,0}
\definecolor{myblue}{rgb}{0,0,0.75}
\definecolor{mymagenta}{cmyk}{0,1,0,0.12}
\definecolor{mygray}{rgb}{0.5,0.5,0.5}

\newif\ifcomments
\commentstrue 

\renewcommand{\vec}{\bm}

\newcommand{\perfcell}[0]{\shortstack{acc shots: \\ {\tiny $2^{6}$-$2^{10}$-$2^{14}$-$\infty$}}}
\newcommand{\qubitcell}[0]{\shortstack{num\\qbit}}
\newcommand{\depthcell}[0]{\shortstack{depth\\{[enc]}}}
\newcommand{\paramcell}[0]{\shortstack{num\\param}}
\newcommand{\gatescell}[0]{\shortstack{2qbg\\{[enc]}}}
\newcommand{\sizecell}[0]{\qubitcell & \paramcell & \depthcell & \gatescell}

\begin{document}

\title{Improving Shot Efficiency of a Perceptron-inspired Quantum Neural Network}





\author{Emiliano Tolotti}
\email{emiliano.tolotti@unitn.it}
\thanks{Corresponding author}
\affiliation{Department of Information Engineering and Computer Science, University of Trento,
Via Sommarive 9, 38123 Trento, Italy}

\author{Sebastian Nagies}
\affiliation{Pitaevskii BEC Center and Department of Physics, University of Trento, Via Sommarive 14,
38123 Trento, Italy}
\affiliation{INFN-TIFPA, Trento Institute for Fundamental Physics and Applications, Trento, Italy}
\affiliation{RIKEN Center for Computational Science (R-CCS), Hyogo 650-0047, Japan}

\author{Enrico Blanzieri}
\affiliation{Department of Information Engineering and Computer Science, University of Trento,
Via Sommarive 9, 38123 Trento, Italy}
\affiliation{INFN-TIFPA, Trento Institute for Fundamental Physics and Applications, Trento, Italy}

\begin{abstract}
    The output of a quantum neural network (QNN) is typically an expectation value estimated from a finite number of measurement repetitions, or shots, making the required shot count a central practical cost. How this cost depends on the architecture has received far less attention than expressivity or trainability. We study it for perceptron-like QNNs that use the SWAP test to measure the similarity between an encoded input and trainable weights on a single auxiliary qubit. We show that their poor low-shot performance stems not from limited expressivity but from a built-in signal-to-noise problem: the measured probability never drops below one half, so weakly overlapping inputs, the typical case, land where shot noise is largest. We remove this bottleneck by entangling the input and weight states before readout, which unlocks the full output range, and by adding a structured circuit layer that exposes phase and population information the standard SWAP test discards. On spiral and Iris classification benchmarks, the modified architecture reaches the original’s accuracy with up to two orders of magnitude fewer shots, and its best configurations match or exceed standard variational quantum circuits, at the cost of additional circuit depth. More broadly, our results show that shot efficiency can be built into QNN architectures and should be weighed alongside expressivity in their design.
\end{abstract}

\maketitle

\section{Introduction}\label{sec:intro}
Quantum neural networks (QNNs) have emerged as a promising
platform for machine learning on near-term quantum hardware~\cite{lloyd_quantum_2013,biamonte_quantum_2017,Schuld2021,Pastorello2023}, combining
the representational power of parametrized quantum circuits with the
  flexibility of classical optimization~\cite{schuld_circuitcentric_2020,cerezo_variational_2021}. 
Two broad families have received particular attention.
The first and more common approach is the variational quantum circuit (VQC), which 
applies a parametrized trainable unitary, an ansatz \cite{Farhi2014,Cincio2018,Rattew2020}, 
to a single data register and is read out via expectation values~\cite{peruzzo_variational_2014}.
The second approach is building QNNs based on quantum perceptron models~\cite{Tacchino2019,tacchino_quantum_2020,Wilkinson2022},
among which are the SWAP test-based QNNs, which use the ancilla-controlled SWAP test~\cite{Buhrman2001}
to compare the input with trainable weight states~\cite{zhao_building_2019,li_quantum_2020,Pastorello2024,Nagies2025d}.
We consider the variant that encodes the input and the weights with the same feature map into separate registers and measures the ancilla qubit directly, which gives the squared overlap between the input and weight states~\cite{Pastorello2024,Nagies2025d}.
While QNNs have been studied extensively in terms of expressivity and trainability,
highlighting fundamental limitations, for instance barren plateaus\cite{mcclean_barren_2018,Cerezo2023,ragone_lie_2024}, 
significantly less is known about their relative measurement efficiency, or shot efficiency,
i.e., how many experimental repetitions (shots) are required to
discriminate their outputs at a given accuracy, in practical settings.

The SWAP test architecture is structurally appealing because
it maps directly to a classical feedforward network: under amplitude
encoding, a single SWAP module implements a quadratic activation on the
cosine similarity between input and weight vectors~\cite{Pastorello2024},
and product-module generalizations yield higher-degree polynomial
activations~\cite{Nagies2025d}.
This connects the architecture to classical
networks with quadratic activations and polynomial layers~\cite{livni_computational_2014,Fan2018,mannelli_optimization_2020}. However, in its original
form the ancilla probability is confined to $[\tfrac12, 1]$, which places
the most informative operating point, at vanishing overlap, at the
statistically most expensive probability $P=\tfrac12$. Variational
circuits, by contrast, can access the full $[0,1]$ output range via
appropriate readout choices, but their expressivity depends critically on
the ansatz depth and the encoding map~\cite{Schuld2021b}.

In this work, we provide a systematic comparison of these trade-offs, 
analyzing the impact of finite shot budgets on expressivity across QNN architectures. 
Considering three standard feature encodings (amplitude, $Z$, and $ZZ$) and benchmark classification tasks ($n$-spiral and Iris), 
we evaluate SWAP test-based QNNs against VQCs equipped with \textit{RealAmplitudes} and \textit{EfficientSU2} ans\"atze, 
quantifying the regimes in which each architecture is preferable under shot-limited conditions. 
To address the measurement efficiency bottleneck of the bare SWAP test, 
we introduce an entangled SWAP-test architecture that augments the SWAP product module with an inter-register entangling layer (\textit{EfficientSU2}), 
extending the ancilla output probability range to $[0,1]$ and mitigating the sampling variance at small overlaps. 
Furthermore, by analyzing the differences between SWAP and parity observables, we propose the Z-XY layer: 
a scalable variational circuit that gives the readout access to the relative phase and 
population imbalance that the SWAP observable discards, while interpolating from the SWAP readout toward a parity‑like (population‑only) readout. 
Finally, we provide a comparative analysis of qubit counts, transpiled circuit depths, and two-qubit gate counts on realistic superconducting hardware topologies, 
providing practical design principles for hardware- and shot-constrained settings.

The paper is organized as follows.
Section~\ref{sec:background} reviews the encoding strategies, variational ans\"atze, and SWAP test-based QNNs.
Section~\ref{sec:hybrid} develops the entangled SWAP-test architecture, deriving the output range extension, analyzing the SWAP vs
parity trade-off, and introducing the Z-XY layer.
Section~\ref{sec:numerics} presents the numerical benchmarks comparing expressivity and shot scaling across architectures.
Section~\ref{sec:discussion} discusses hardware trade-offs in qubit overhead and circuit depth.
Section~\ref{sec:conclusion} summarizes the findings and discusses their
implications for practical QNN design.


\section{Background}\label{sec:background}

This section introduces the background shared by all architectures present in
this work. Section~\ref{subsec:encoding_circuits} reviews the three feature
encodings and the input--weight overlaps they induce.
Sections~\ref{sec:swap-qnn} and~\ref{sec:vqc} define the two QNN families we
compare, SWAP test-based QNNs and variational quantum circuits (VQCs).
Section~\ref{sec:readout-statistics} summarizes the measurement statistics
that influence their circuit shot cost.

\subsection{Feature encodings}\label{subsec:encoding_circuits}

A feature map $x\mapsto\ket{\phi(x)}$ encodes a classical input
$x\in\mathbb{R}^d$ into a quantum state, and it is a central decision
in QNN architectures processing classical data. It fixes the number of qubits
$\delta$ of a data register and the state preparation cost, and it
determines the class of functions a QNN can represent~\cite{Schuld2021b}. 
We consider three standard feature maps, all available in
\texttt{qiskit}~\cite{javadi-abhari_quantum_2024}: 
amplitude encoding, first-order Pauli-$Z$ feature map, 
and the second-order Pauli-$ZZ$ feature map, summarized in Table~\ref{tab:encodings}. 
The SWAP test-based QNNs considered here access the data only through
the overlap between an encoded input and an encoded weight vector $w$, so for
each map we also give $\lvert\braket{\phi(x)|\phi(w)}\rvert^{2}$.

\subsubsection{Amplitude encoding}

Amplitude encoding maps a unit-norm normalized input vector into the amplitudes of
a quantum state on $\delta=\lceil\log_2 d\rceil$ qubits~\cite{schuld_supervised_2018},
\begin{equation}
  \ket{\phi_{\mathrm{amp}}(x)}
  \;=\;
  \frac{1}{\lVert x\rVert}\sum_{i=1}^{d}x_i\,\ket{i-1},
  \label{eq:amplitude-encoding}
\end{equation}
where $\{\ket{i}\}_{i=0}^{2^{\delta}-1}$ is the computational basis and $x$ is
zero-padded to dimension $2^{\delta}$ if necessary. The exponential
compression in qubit number is traded for state preparation complexity. An arbitrary
amplitude-encoded state requires $\mathcal{O}(2^{\delta})=\mathcal{O}(d)$
\textsc{cnot} gates in general~\cite{mottonen_transformation_2005, shende_synthesis_2006}, 
although approximate schemes can reduce this
cost~\cite{Nakaji2022,Malz2024}, and QRAM-based approaches can in principle
prepare states with logarithmic query complexity~\cite{Giovannetti2008,Berti2025,Shen2025}.

The normalization discards the overall norm $\lVert x \rVert$ while retaining
the normalized amplitudes.
Any information carried by the magnitude of the vector
must be supplied explicitly, for example by appending
it as an additional feature, as we do in
Sec.~\ref{sec:experimental-setup}. 
The overlap is the squared cosine similarity,
$\lvert\braket{\phi_{\mathrm{amp}}(x)|\phi_{\mathrm{amp}}(w)}\rvert^{2}
=(\hat{x}\cdot\hat{w})^{2}$ with $\hat{x}=x/\lVert x\rVert$.

\subsubsection{Z encoding}
\label{sec:z-encoding}

The first-order Pauli-$Z$ feature map, from now on \emph{$Z$ encoding},
encodes each feature in the phase of one qubit, so that $\delta=d$. With a
single repetition,
it reads
\begin{align}
  U_{Z}(x)&=\Biggl[\bigotimes_{m=1}^{d}P(2x_m)\Biggr]H^{\otimes d},
  \\
  \ket{\phi_{Z}(x)}&=\bigotimes_{m=1}^{d}
  \frac{\ket{0}+e^{2ix_m}\ket{1}}{\sqrt{2}},
  \label{eq:z-encoding}
\end{align}
where $H$ is the Hadamard gate and
$P(2x_m)=\mathrm{diag}(1,e^{2ix_m})$ is the phase gate used by
\texttt{qiskit}'s \texttt{ZFeatureMap} [Fig.~\ref{fig:feature-maps}(a)].
The encoded state is an unentangled
product of single-qubit states, prepared in constant depth without
two-qubit gates. 
Hence, the overlap factorizes over features,
$\lvert\braket{\phi_{Z}(x)|\phi_{Z}(w)}\rvert^{2}
=\prod_{m=1}^{d}\cos^{2}(x_m-w_m)$.

\subsubsection{ZZ encoding}
\label{sec:zz-encoding}

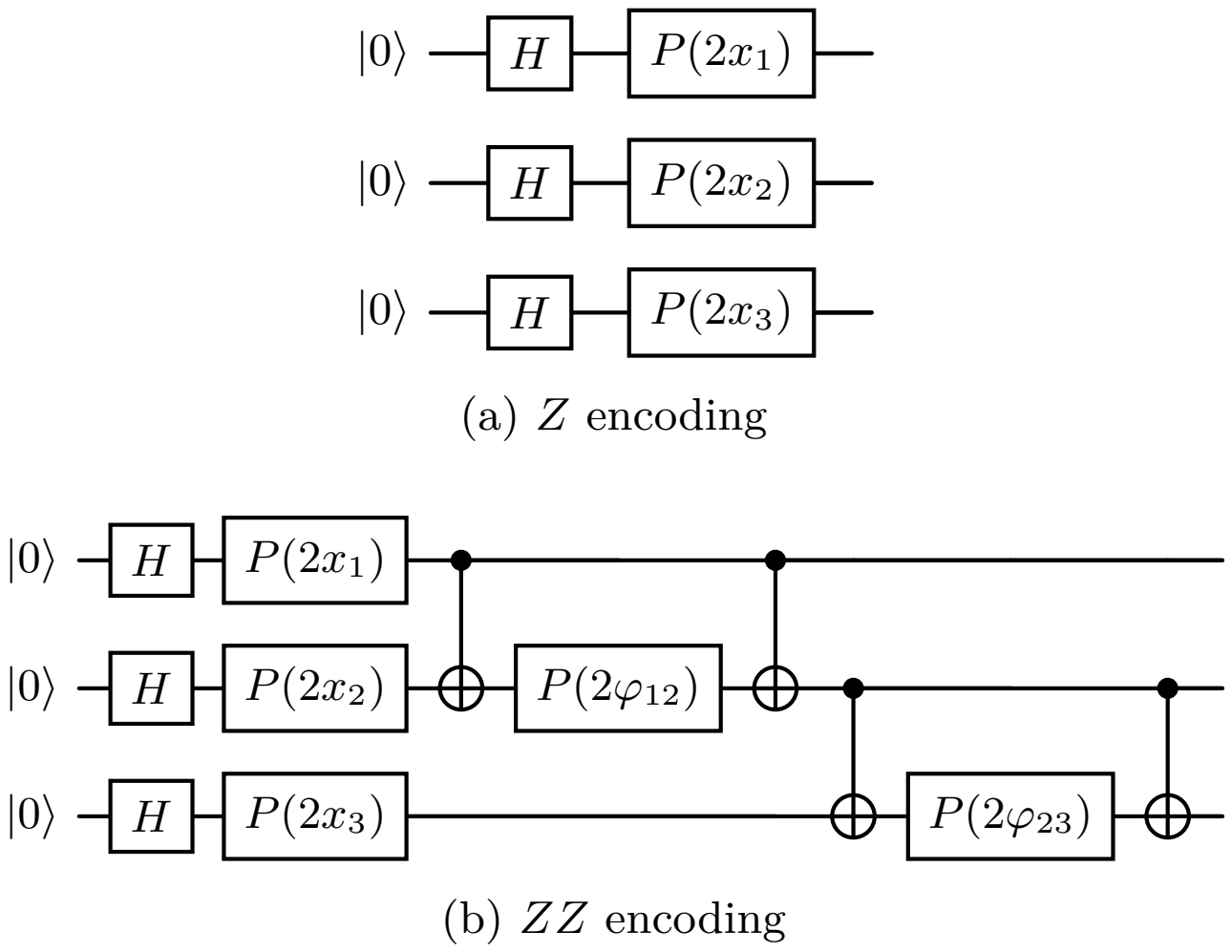
\begin{figure}[t]
  \centering
  \begin{minipage}{\columnwidth}
    \centering
    \begin{quantikz}[column sep=0.4cm, row sep=0.3cm]
      \lstick{$\ket{0}$} & \gate{H} & \gate{P(2 x_1)} & \qw \\
      \lstick{$\ket{0}$} & \gate{H} & \gate{P(2 x_2)} & \qw \\
      \lstick{$\ket{0}$} & \gate{H} & \gate{P(2 x_3)} & \qw
    \end{quantikz}\\[0.4em]
    (a) $Z$ encoding
  \end{minipage}\\[1.2em]
  \begin{minipage}{\columnwidth}
    \centering
    \resizebox{\columnwidth}{!}{%
      \begin{quantikz}[column sep=0.22cm, row sep=0.3cm]
        \lstick{$\ket{0}$} & \gate{H} & \gate{P(2 x_1)} & \ctrl{1} & \qw                  & \ctrl{1} & \qw      & \qw                  & \qw      & \qw \\
        \lstick{$\ket{0}$} & \gate{H} & \gate{P(2 x_2)} & \targ{}  & \gate{P(2 \varphi_{12})} & \targ{}  & \ctrl{1} & \qw                  & \ctrl{1} & \qw \\
        \lstick{$\ket{0}$} & \gate{H} & \gate{P(2 x_3)} & \qw      & \qw                  & \qw      & \targ{}  & \gate{P(2 \varphi_{23})} & \targ{}  & \qw
      \end{quantikz}%
    }\\[0.4em]
    (b) $ZZ$ encoding
  \end{minipage}
  \caption{Circuits implementing (a) the $Z$ encoding and (b) an illustrative
    linear-entanglement version of the $ZZ$ encoding for $x\in\mathbb{R}^{3}$.
    The simulations use full entanglement. Here
    $P(\theta)=\mathrm{diag}(1,e^{i\theta})$ is the single-qubit phase gate
    and $\varphi_{mn}=(\pi-x_m)(\pi-x_n)$ is the pairwise data map. Both
    circuits follow the definitions implemented in
    \texttt{qiskit}~\cite{javadi-abhari_quantum_2024}.}
  \label{fig:feature-maps}
\end{figure}

The second-order Pauli-$Z$ feature map, or \emph{$ZZ$ encoding}, extends
Sec.~\ref{sec:z-encoding} with two-qubit phase gates that depend on pairs of
features~\cite{havlicek_supervised_2019}:
\begin{align}
  U_{ZZ}(x) &=
  \Biggl[\,\prod_{(m,n)\in E}
  \operatorname{CNOT}_{m,n}P_n(2\varphi_{mn}(x))
  \operatorname{CNOT}_{m,n}\Biggr]
  \nonumber\\
  &\quad\times\Biggl[\,\bigotimes_{m=1}^{d}P(2x_m)\Biggr]H^{\otimes d},
  \label{eq:zz-encoding}
\end{align}
with the \texttt{qiskit} pairwise data map
$\varphi_{mn}(x)=(\pi-x_m)(\pi-x_n)$. Up to a global phase, each two-qubit
factor is the Pauli-exponential form
$e^{-i\varphi_{mn}Z_mZ_n}$ of Ref.~\cite{havlicek_supervised_2019}
[Fig.~\ref{fig:feature-maps}(b)].

The entanglement pattern is defined by the edge set $E$. For full entanglement,
$E=\{(m,n):m<n\}$, the $d(d-1)/2$ two-qubit rotations commute and can be
executed with $\mathcal{O}(d)$ logical depth with all-to-all connectivity. For
linear entanglement, $E=\{(m,m+1)\}$, and the $d-1$ rotations fit in constant
depth. In both cases, limited hardware connectivity and routing can increase
the physical depth. In this work we use full entanglement, 
while Fig.~\ref{fig:feature-maps}(b) shows a linear variant for illustration.
The resulting state is entangled, and the overlap does not factorize over
features.

\begin{table}[t]
  \caption{Feature maps used in this work (one repetition; full entanglement
    for $ZZ$). Gate counts and depths refer to the logical circuit before
    transpilation, and $\hat{x}=x/\lVert x\rVert$.}
  \label{tab:encodings}
  \addtolength{\tabcolsep}{-0.6pt}
  \begin{ruledtabular}
    \begin{tabular}{lcccc}
      Encoding & $\delta$ & 2-qubit gates & Depth &
      $\lvert\braket{\phi(x)|\phi(w)}\rvert^{2}$\\
      \hline
      Amplitude & $\lceil\log_2 d\rceil$ & $\mathcal{O}(d)$ & $\mathcal{O}(d)$
                & $(\hat{x}\cdot\hat{w})^{2}$\\
      $Z$       & $d$ & $0$ & $\mathcal{O}(1)$
                & $\prod_m\cos^{2}(x_m-w_m)$\\
      $ZZ$      & $d$ & $d(d-1)$ & $\mathcal{O}(d)$ & no product form\\
    \end{tabular}
  \end{ruledtabular}
\end{table}

For unstructured or random inputs and weights, these overlaps suffer from the curse of dimensionality and can become small as the dimension grows. For $\hat{x}$ uniformly
distributed on the unit sphere,
$\mathbb{E}\bigl[(\hat{x}\cdot\hat{w})^{2}\bigr]=1/d$, while independent,
uniformly distributed phase differences give
$\mathbb{E}\bigl[\prod_m\cos^{2}(x_m-w_m)\bigr]=2^{-d}$, both of which are exponentially small in the number of qubits. 
These estimates exhibit the same exponential decay seen in the concentration of quantum-kernels~\cite{thanasilp_exponential_2024}, 
despite them being about the variance of inner products between input--input and not input--weight overlaps.
These random-vector estimates motivate the shot-cost analysis.
However, the weights are learned rather than random, so they do not represent directly the behavior of trained models.

\subsection{SWAP test-based quantum neural networks}
\label{sec:swap-qnn}

\begin{figure}[t]
  \centering
  \begin{minipage}{\columnwidth}
    \centering
    \begin{quantikz}[column sep=0.3cm, row sep=0.4cm]
        \lstick{$\ket{0}$} & & \gate{H} & \ctrl{2} &  \gate{H} & \meter{} & \setwiretype{c} \\
        \lstick{$\ket{\phi(x)}$} & \qwbundle{\delta} & & \targX{} & & & \\
        \lstick{$\ket{\phi(w)}$} & \qwbundle{\delta} & & \targX{} & & &
    \end{quantikz}\\[0.4em]
    (a) SWAP test module
  \end{minipage}\\[1.2em]
  \begin{minipage}{\columnwidth}
    \centering
    \resizebox{\columnwidth}{!}{%
      \begin{quantikz}[column sep=0.25cm, row sep=0.4cm]
        \lstick{$\ket{0}$} & & \gate{H} & \ctrl{2} & \ \ldots \ & \ctrl{5} & \gate{H} & \meter{} & \setwiretype{c} \\
        \lstick{$\ket{\phi(x)}$} & \qwbundle{\delta} & & \targX{} & & & & & \rstick[5]{$\times k$}\\
        \lstick{$\ket{\phi(w_{i1})}$} & \qwbundle{\delta} & & \targX{} & & & & &\\
        \setwiretype{n} \ldots & & & & \ldots\\
        \lstick{$\ket{\phi(x)}$} & \qwbundle{\delta} & & & & \targX{} & & &\\
        \lstick{$\ket{\phi(w_{ik})}$} & \qwbundle{\delta} & & & & \targX{} & & &
      \end{quantikz}%
    }\\[0.4em]
    (b) SWAP test product module
  \end{minipage}
  \caption{
    SWAP test-based quantum neural network modules.
    (a)~SWAP test module: a single SWAP test circuit.
    (b)~SWAP test product module: $k$ SWAP tests sharing the same ancilla
    qubit.
    }
    \label{fig:swap-modules}
\end{figure}
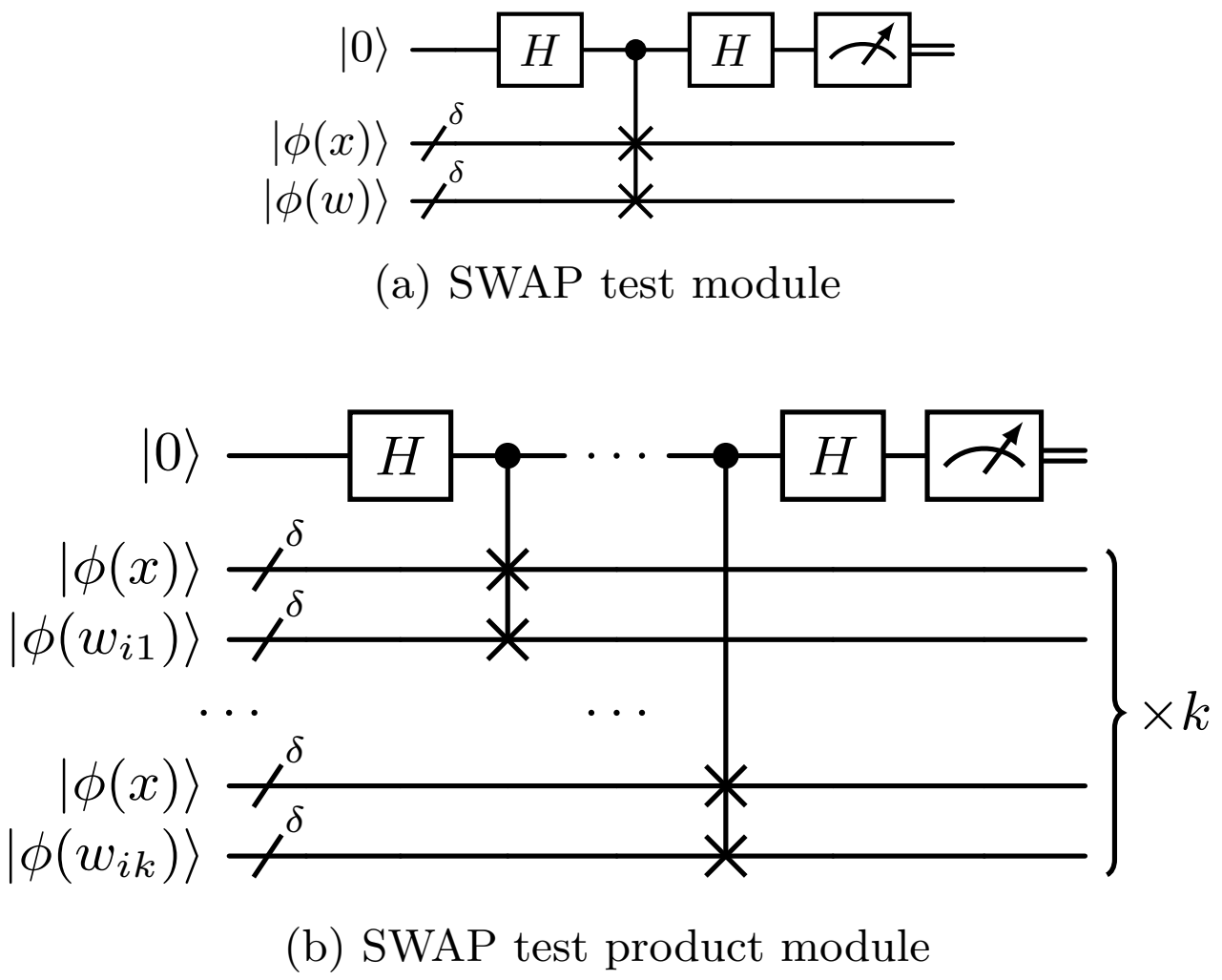

The SWAP test-based QNNs considered in this work store their trainable
parameters in weight vectors $w$~\cite{Pastorello2024,Nagies2025d}. 
Each weight vector is encoded, with the
same feature map as the input, into a separate weight register, which is then
compared with the input register through a SWAP test~\cite{Buhrman2001}, 
as shown by the basic module [Fig.~\ref{fig:swap-modules}(a)]. An ancilla prepared
in $\ket{+}$ controls a SWAP between an input register $A$ in state
$\ket{\phi(x)}$ and a weight register $B$ in state $\ket{\phi(w)}$, and is
then measured in the $X$ basis. The ancilla yields outcome $0$ with
probability
\begin{equation}
  P(0) \;=\; \tfrac{1}{2}\bigl(1 + \lvert\braket{\phi(x) | \phi(w)}\rvert^{2}\bigr).
  \label{eq:swap-test}
\end{equation}

Under amplitude encoding,
$P(0)=\tfrac{1}{2}\bigl[1+(\hat{x}\cdot\hat{w})^{2}\bigr]$, so a module acts
as a perceptron on normalized vectors with a quadratic activation. A network
of such modules is equivalent to a classical two-layer feedforward
network~\cite{Pastorello2024}. For $Z$ and $ZZ$ encoding, the overlap
(Table~\ref{tab:encodings}) is not a function of a linear pre-activation
$x\cdot w$, so the perceptron analogy is only structural. 

The product module [Fig.~\ref{fig:swap-modules}(b)],
generalizes the perceptron using $k$ register pairs
$(A_j,B_j)_{j=1}^{k}$. Each register $A_j$ is prepared in $\ket{\phi(x)}$ and each
$B_j$ in $\ket{\phi(w_{ij})}$, with independent weight vectors $w_{ij}$. All
controlled SWAPs share the same ancilla, and product module $i$ yields
\begin{equation}
  P(0)_{i}
  \;=\;
  \frac{1}{2}\Bigl(1 + \prod_{j=1}^{k} \lvert\braket{\phi(x) | \phi(w_{ij})}\rvert^{2}\Bigr)
  \label{eq:product-module}
\end{equation}
on $2k\delta+1$ qubits. 
The original SWAP test-based perceptron is recovered for $k=1$. 
Under amplitude encoding,
the product of $k$ squared cosine similarities is a homogeneous polynomial of
degree $2k$ in $\hat{x}$ with $k$ independent weight vectors. Modules with $k>1$ are required to represent functions such as
the high-dimensional parity, which cannot be represented by the quadratic ($k=1$)
architecture~\cite{Nagies2025d}.

A full QNN combines $N$ product modules, executed as separate circuits,
through a classical output layer~\cite{Pastorello2024,Nagies2025d},
\begin{equation}
  f(x; \{w\}, c, b)
  \;=\;
  \sum_{i=1}^{N} c_{i}\, \bigl(2P(0)_{i}-1\bigr) \,+\, b .
  \label{eq:swap-qnn-output}
\end{equation}
The trainable parameters consist of the $Nk$ weight vectors $w_{ij}$, each
augmented by a constant feature that acts as a per-module
bias~\cite{Nagies2025d}, and the classical coefficients $c_i$ and bias $b$.
Increasing $N$ widens the network, and increasing $k$ raises the polynomial
degree. Each factor in Eq.~\eqref{eq:product-module} lies in $[0,1]$, so
\begin{equation}
  P(0)_{i}\in\bigl[\tfrac{1}{2},1\bigr]
  \label{eq:swap-range}
\end{equation}
for all inputs and weights. The consequences of this output range for the shot
cost are discussed in Sec.~\ref{sec:readout-statistics}, and
Sec.~\ref{sec:hybrid} shows a method to improve it.

\subsubsection{Alternative overlap estimators}

Two other circuits estimate the same overlaps with different resources. The
\emph{direct-overlap} (compute--uncompute) circuit~\cite{havlicek_supervised_2019}
applies $U_w^{\dagger}U_x$ to $\ket{0}^{\otimes\delta}$, where
$U_x\ket{0}^{\otimes\delta}=\ket{\phi(x)}$. It estimates
$\lvert\braket{\phi(x)|\phi(w)}\rvert^{2}$ as the probability of the all-zero
measurement. Compared with the SWAP test, it needs $\delta$ instead of
$2\delta+1$ qubits per factor and no controlled SWAPs, at the cost of twice
the encoding depth and a $\delta$-qubit measurement. It also provides a
lower-variance estimator of the overlap
(Appendix~\ref{app:direct-overlap}).

The \emph{destructive} SWAP test~\cite{GarciaEscartin2013,Cincio2018} 
replaces the ancilla and controlled SWAPs with CNOT gates between corresponding
qubits, followed by Hadamards on one register and measurement of all qubits.
The SWAP-test output value is computed classically from the outcome bits as
$(-1)^{\sum_q a_q b_q}$, giving the
same statistics as Eq.~\eqref{eq:swap-test}.
This version has a constant logical circuit depth 
but it requires a wider measurement that collapses the registers,
so its depth advantage can be offset by readout errors or hardware constraints.
Because its output statistics coincide with Eq.~\eqref{eq:swap-test}, 
we do not benchmark it separately as it would not change the shot cost analysis of Sec.~\ref{sec:readout-statistics}.

\subsection{Variational quantum circuits}
\label{sec:vqc}

VQCs apply a parametrized trainable unitary to the encoded input state and measure a
fixed observable. We consider the parity readout
\begin{equation}
  f_{\mathrm{VQC}}(x;\theta)
  =\bra{0}U^{\dagger}(x,\theta)\,Z^{\otimes n}\,U(x,\theta)\ket{0}
  \in[-1,1],
  \label{eq:parity-readout}
\end{equation}
obtained by measuring all $n$ qubits in the computational basis.
For $Z$ and $ZZ$ encoding we use data
re-uploading~\cite{perez-salinas_data_2020,Schuld2021b}, 
in which encoding and trainable layers alternate $r$ times, enlarging the set
of accessible Fourier frequencies~\cite{Schuld2021b}. For amplitude encoding
the state preparation is applied once ($r=1$).

For the trainable layers we consider two hardware-efficient
ans\"atze~\cite{Kandala2017} 
from \texttt{qiskit}'s circuit library~\cite{javadi-abhari_quantum_2024},
\texttt{RealAmplitudes} and \texttt{EfficientSU2}. Both alternate layers of
parametrized single-qubit rotations with a fixed \textsc{cnot} entangling
layer $\mathcal{E}$ and differ only in the single-qubit block. These ans\"atze provide
general-purpose circuit layouts which are efficient but have limited problem-specific inductive bias.
Increasing the depth can improve expressivity, but also makes optimization
more difficult because of barren plateaus~\cite{mcclean_barren_2018,holmes_connecting_2022}.
This issue can also arise by using global observables, such as the parity in
Eq.~\eqref{eq:parity-readout} and the SWAP observable, even at shallow depth
~\cite{cerezo_cost_2021}. 

\subsubsection{RealAmplitudes}
\label{sec:real-amplitudes}

For $r$ repetitions, \texttt{RealAmplitudes} reads
\begin{equation}
  U_{\mathrm{RA}}(\theta)
  \;=\;
  \mathcal{R}_y(\theta^{(r)})
  \prod_{\ell=1}^{r}
  \Bigl[\, \mathcal{E}\,\mathcal{R}_y(\theta^{(\ell-1)}) \Bigr],
  \label{eq:real-amplitudes}
\end{equation}
where
$\mathcal{R}_y(\theta^{(\ell)})=\bigotimes_{m=1}^{n}R_y(\theta_m^{(\ell)})$
is a layer of single-qubit $R_y$ rotations and the $\ell=1$ factor acts
first. The ansatz has $(r+1)\,n$ parameters. Figure~\ref{fig:vqc-ansatze}(a)
shows a linear-entanglement layout for $n=3$ and $r=1$; the simulations use
full entanglement.
Acting on $\ket{0}$, the $R_y$ rotation produces only real single-qubit states,
$\cos(\theta/2)\ket{0}+\sin(\theta/2)\ket{1}$. Since both $R_y$ and CNOT
have real matrix elements, a \texttt{RealAmplitudes} circuit preserves real
amplitudes for real inputs. The
$Z$ and $ZZ$ encodings produce complex states $\ket{\psi}$. The off-diagonal
elements $\psi_a^*\psi_b$ of the corresponding density matrix contain the
coherences, including their real and imaginary parts. Without
re-uploading, the effective observable
$O=U_{\mathrm{RA}}^{T}Z^{\otimes n}U_{\mathrm{RA}}$ is then real symmetric,
and the output
\begin{equation}
  \bra{\psi}O\ket{\psi}
  =\sum_a O_{aa}\lvert\psi_a\rvert^{2}
  +2\sum_{a<b}O_{ab}\,\mathrm{Re}\bigl(\psi_a^{*}\psi_b\bigr).
\end{equation}
Thus, this readout depends only on the real parts of the encoded coherences;
their imaginary parts do not contribute to the output.
The SWAP observable has the same blind spot, which we identify and address in
Sec.~\ref{sec:hybrid}.

\subsubsection{EfficientSU2}

\begin{figure}[t]
  \centering
  \begin{minipage}{\columnwidth}
    \centering
    \begin{quantikz}[column sep=0.3cm, row sep=0.3cm]
      \lstick{$\ket{0}$} & \gate{R_y(\theta_1^{(0)})} & \ctrl{1} & \qw      & \gate{R_y(\theta_1^{(1)})} & \qw \\
      \lstick{$\ket{0}$} & \gate{R_y(\theta_2^{(0)})} & \targ{}  & \ctrl{1} & \gate{R_y(\theta_2^{(1)})} & \qw \\
      \lstick{$\ket{0}$} & \gate{R_y(\theta_3^{(0)})} & \qw      & \targ{}  & \gate{R_y(\theta_3^{(1)})} & \qw
    \end{quantikz}\\[0.4em]
    (a) \texttt{RealAmplitudes}
  \end{minipage}\\[1.2em]
  \begin{minipage}{\columnwidth}
    \centering
    \resizebox{\columnwidth}{!}{%
      \begin{quantikz}[column sep=0.25cm, row sep=0.3cm]
        \lstick{$\ket{0}$} & \gate{R_y(\theta_{1,y}^{(0)})} & \gate{R_z(\theta_{1,z}^{(0)})} & \ctrl{1} & \qw      & \gate{R_y(\theta_{1,y}^{(1)})} & \gate{R_z(\theta_{1,z}^{(1)})} & \qw \\
        \lstick{$\ket{0}$} & \gate{R_y(\theta_{2,y}^{(0)})} & \gate{R_z(\theta_{2,z}^{(0)})} & \targ{}  & \ctrl{1} & \gate{R_y(\theta_{2,y}^{(1)})} & \gate{R_z(\theta_{2,z}^{(1)})} & \qw \\
        \lstick{$\ket{0}$} & \gate{R_y(\theta_{3,y}^{(0)})} & \gate{R_z(\theta_{3,z}^{(0)})} & \qw      & \targ{}  & \gate{R_y(\theta_{3,y}^{(1)})} & \gate{R_z(\theta_{3,z}^{(1)})} & \qw
      \end{quantikz}%
    }\\[0.4em]
    (b) \texttt{EfficientSU2}
  \end{minipage}
  \caption{Hardware-efficient ans\"atze used in this work, shown for $n=3$
    qubits, $r=1$ repetition, and a linear entanglement pattern for
    readability. The simulations use full entanglement.
    (a)~\texttt{RealAmplitudes}: alternating layers of single-qubit $R_y$
    rotations and \textsc{cnot} gates, terminated by a final $R_y$ layer.
    (b)~\texttt{EfficientSU2}: same structure with each single-qubit block
    replaced by an $R_y$--$R_z$ pair.}
    \label{fig:vqc-ansatze}
\end{figure}
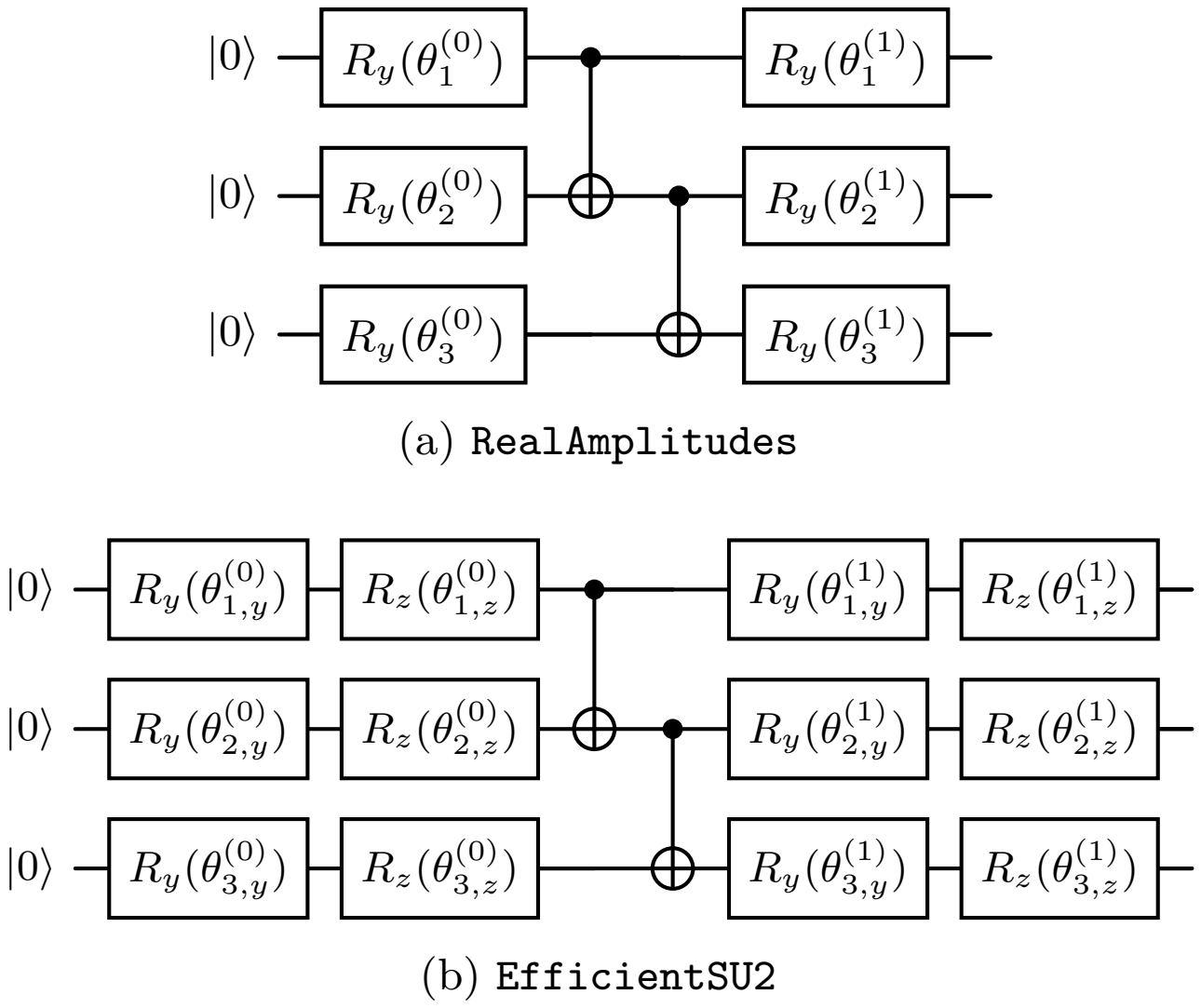

\texttt{EfficientSU2} adds a $R_z$ gate before each $R_y$ rotation:
\begin{equation}
  U_{\mathrm{EffSU2}}(\theta)
  \;=\;
  \mathcal{R}_{zy}(\theta^{(r)})
  \prod_{\ell=1}^{r}
  \Bigl[\, \mathcal{E}\,\mathcal{R}_{zy}(\theta^{(\ell-1)}) \Bigr],
  \label{eq:efficient-su2}
\end{equation}
with
$\mathcal{R}_{zy}(\theta^{(\ell)})=\bigotimes_{m=1}^{n}
R_z(\theta_{m,z}^{(\ell)})\,R_y(\theta_{m,y}^{(\ell)})$ and the same
entangling layer $\mathcal{E}$ as in Eq.~\eqref{eq:real-amplitudes}. It has
$2(r+1)\,n$ parameters [Fig.~\ref{fig:vqc-ansatze}(b)]. Each $R_zR_y$
block acts on one qubit and can prepare any single-qubit pure state from
$\ket{0}$, up to a global phase.
Setting all $\theta_{m,z}^{(\ell)}=0$ recovers
Eq.~\eqref{eq:real-amplitudes}, so at equal $r$ the model class of
\texttt{EfficientSU2} contains that of \texttt{RealAmplitudes}.
\texttt{EfficientSU2} is also used as the inter-register entangling layer of
the joint architectures introduced in Sec.~\ref{sec:hybrid}.

In the simulations, $\mathcal{E}$ uses full entanglement, with one
\textsc{cnot} for each qubit pair. With all-to-all connectivity, disjoint
two-qubit gates can be executed in parallel, giving depth $\mathcal{O}(n)$.
The number of two-qubit gates and the depth of the ansatz scale quadratically and linearly with $n$, respectively,
(cf.\ the resource scalings in Appendix~\ref{app:resource-scalings}). 
The circuits in Fig.~\ref{fig:vqc-ansatze} use a linear entanglement pattern for
readability.

\subsection{Readout statistics and shot cost}
\label{sec:readout-statistics}

The two QNN families use different measurement readouts. The SWAP architecture
uses the ancilla probability $P(0)$, while the VQC uses the parity expectation.
For the shot statistics, both can be viewed as measurements of a
$\pm1$-valued observable $O$: $O=\mathrm{SWAP}$ for the SWAP circuit and
$O=Z^{\otimes n}$ for the VQC. If $p$ denotes the probability of the
$+1$ outcome of this observable, then $\langle O\rangle=2p-1$, and the
sample-mean estimator has variance
\begin{equation}
  \mathrm{Var}\bigl(\widehat{\langle O\rangle}\bigr)
  =\frac{4p(1-p)}{N_{\mathrm{shots}}}
  =\frac{1-\langle O\rangle^{2}}{N_{\mathrm{shots}}},
  \label{eq:binomial-variance}
\end{equation}
which is maximal at $\langle O\rangle=0$ and vanishes only at
$\langle O\rangle=\pm1$.

The two readouts have different zero-variance endpoints that they can
reach. For the parity readout, $\langle O\rangle\in[-1,1]$, so a trained VQC
can push the two classes towards opposite endpoints, while for the SWAP product
modules, Eq.~\eqref{eq:swap-range} gives
$\langle O\rangle=\prod_j\lvert\braket{\phi(x)|\phi(w_{ij})}\rvert^{2}
\in[0,1]$, so only one endpoint is accessible. Any input with small overlaps,
which is the typical case according to Sec.~\ref{subsec:encoding_circuits},
gives $\langle O\rangle\approx0$, where the variance is maximal.

The direct-overlap circuit provides a lower-variance estimator of the same
overlap; see Appendix~\ref{app:direct-overlap} for the variance comparison.
Section~\ref{sec:hybrid} shows
that entangling the input and weight registers lifts the restriction of
Eq.~\eqref{eq:swap-range} to $\langle\mathrm{SWAP}\rangle\in[-1,1]$.

\section{An entangled SWAP-test quantum neural network}\label{sec:hybrid}
In this section, we introduce the entangled SWAP-test architecture shown in
Fig.~\ref{fig:entangled-swap-arch}. It is a product module of
Sec.~\ref{sec:swap-qnn} (Fig.~\ref{fig:swap-modules}(b)) in which each register
pair is prepared by the feature maps of the input and weight registers, coupled
by an \texttt{EffSU2} entangler and a $Z$-$XY$ layer, and then read out by the
shared-ancilla SWAP test. Each of the $N$ modules is a separate circuit, and
their rescaled ancilla probabilities are combined by the linear classical
readout of Eq.~\eqref{eq:swap-qnn-output}.
We first analyze the measurement statistics of generalized SWAP circuits, 
demonstrating how entanglement between input and weight registers expands the ancilla output range from $[\tfrac{1}{2}, 1]$ to $[0, 1]$. 
We then contrast the SWAP readout with standard parity measurements to identify the algebraic blind spots of the SWAP observable, 
and construct the Z-XY layer as a targeted layer that interpolates from the SWAP readout toward a parity‑like readout.



\begin{figure*}[t]
    \centering
    \colorlet{modborder}{blue!45!black}
    \begin{tabular}{@{}c@{\hspace{0.005\textwidth}}c@{}}
    \begin{minipage}[c]{0.54\textwidth}
        \centering
        \sbox0{\scalebox{0.68}{
        \begin{quantikz}[column sep=0.12cm, row sep=0.18cm]
            \lstick{$\ket{0}$} & & & & & & & \gate{H} & \ctrl{1} & \ldots & \ctrl{4} & \gate{H} & \meter{} & \setwiretype{c} & \rstick{$\hat{P}_i(0)\in[0,1]$} \\
            \lstick{$\ket{0}^{\otimes\delta}$} & \qwbundle{\delta} & & \gate[style={fill=gray!12}]{U_\phi(\mathbf{x})} & \gate[wires=2,style={fill=teal!12}]{\text{EffSU2}^{(1)}} & \gate[wires=2,style={fill=blue!10}]{V_Z^{(1)}} & \gate[wires=2,style={fill=red!10}]{V_{XY}^{(1)}} & & \swap{1} & & & & & & \rstick[5]{$k$ pairs} \\
            \lstick{$\ket{0}^{\otimes\delta}$} & \qwbundle{\delta} & & \gate[style={fill=gray!12}]{U_\phi(\mathbf{w}_{i1})} & & & & & \targX{} & & & & & & \\
            \setwiretype{n} \vdots & & & & & & & & \ldots & & & & & & \\
            \lstick{$\ket{0}^{\otimes\delta}$} & \qwbundle{\delta} & & \gate[style={fill=gray!12}]{U_\phi(\mathbf{x})} & \gate[wires=2,style={fill=teal!12}]{\text{EffSU2}^{(k)}} & \gate[wires=2,style={fill=blue!10}]{V_Z^{(k)}} & \gate[wires=2,style={fill=red!10}]{V_{XY}^{(k)}} & & & & \swap{1} & & & & \\
            \lstick{$\ket{0}^{\otimes\delta}$} & \qwbundle{\delta} & & \gate[style={fill=gray!12}]{U_\phi(\mathbf{w}_{ik})} & & & & & & & \targX{} & & & &
        \end{quantikz}
        }}%
        \begin{tikzpicture}
            \node[inner xsep=5pt, inner ysep=8pt] (modcontent) {\usebox0};

            \draw[modborder, thick, rounded corners=5pt]
                (modcontent.south west) rectangle (modcontent.north east);

            \node[
                fill=white,
                draw=modborder,
                rounded corners=2pt,
                inner xsep=5pt,
                inner ysep=2pt,
                font=\scriptsize\bfseries,
                text=modborder
            ] at (modcontent.north) {Module $\mathcal{M}_i(\mathbf{W}_i, \boldsymbol{\vartheta}_i)$};
        \end{tikzpicture}
    \end{minipage} &
    \begin{minipage}[c]{0.45\textwidth}
        \centering
        \scalebox{0.90}{
        \begin{tikzpicture}[
            >=Stealth,
            inblock/.style={draw=black!75, rounded corners=2pt, fill=gray!8, minimum width=1.15cm, minimum height=0.82cm, font=\footnotesize, align=center},
            modblock/.style={draw=modborder, thick, rounded corners=3pt, fill=white, minimum width=2.85cm, minimum height=0.62cm, font=\footnotesize, align=center},
            sumblock/.style={draw=black!75, circle, fill=gray!8, minimum size=0.80cm, font=\small},
            finaltext/.style={font=\small, align=left},
            edgetext/.style={fill=white, inner sep=1.2pt, font=\scriptsize}
        ]
            \node[modblock] (m2) {\textbf{\textcolor{modborder}{Module $\mathcal{M}_2(\mathbf{W}_2,\boldsymbol{\vartheta}_2)$}}};
            \node[modblock, above=0.26cm of m2] (m1) {\textbf{\textcolor{modborder}{Module $\mathcal{M}_1(\mathbf{W}_1,\boldsymbol{\vartheta}_1)$}}};
            \node[below=0.05cm of m2, font=\small] (mdots) {$\vdots$};
            \node[right=-0.04cm of mdots, yshift=-0.09cm, font=\footnotesize, text=black!80] (nlab) {$N$ modules};
            \node[modblock, below=0.05cm of mdots] (mN) {\textbf{\textcolor{modborder}{Module $\mathcal{M}_N(\mathbf{W}_N,\boldsymbol{\vartheta}_N)$}}};

            \node[inblock, left=0.80cm of m2, yshift=-0.20cm] (xin) {$\mathbf{x}\in\mathbb{R}^d$\\[-1pt]\tiny $(+1\text{ bias})$};

            \node[sumblock, right=1.25cm of m2, yshift=-0.20cm] (sum) {$\sum$};
            \node[finaltext, right=0.30cm of sum] (fx) {$f(\mathbf{x})$};
            \node[above=0.36cm of sum, font=\scriptsize] (bias) {$+b$};

            \draw[->] (xin.east) -- ++(0.30,0) |- (m1.west);
            \draw[->] (xin.east) -- ++(0.30,0) |- (m2.west);
            \draw[->] (xin.east) -- ++(0.30,0) |- (mN.west);

            \draw[->] (m1.east) -- node[edgetext, pos=0.55] {$c_1$} (sum.145);
            \draw[->] (m2.east) -- node[edgetext, pos=0.55] {$c_2$} (sum.180);
            \draw[->] (mN.east) -- node[edgetext, pos=0.55] {$c_N$} (sum.215);
            \draw[->] (bias.south) -- (sum.north);
            \draw[->] (sum.east) -- (fx.west);
        \end{tikzpicture}
        }
    \end{minipage} \\[6.5em]
    \begin{minipage}[c]{0.54\textwidth}
        \centering
        {\scriptsize
        \tikz[baseline=-0.4ex]\draw[fill=gray!12,draw=black!70] (0,0) rectangle (0.20,0.20);~Encoding ($U_\phi$)\quad
        \tikz[baseline=-0.4ex]\draw[fill=teal!12,draw=black!70] (0,0) rectangle (0.20,0.20);~Entangler (\texttt{EffSU2})}\\[0.15em]
        {\scriptsize
        \tikz[baseline=-0.4ex]\draw[fill=blue!10,draw=black!70] (0,0) rectangle (0.20,0.20);%
        \tikz[baseline=-0.4ex]\draw[fill=red!10,draw=black!70] (0.20,0) rectangle (0.40,0.20);~$Z$-$XY$ layer ($V_Z$, $V_{XY}$)}
    \end{minipage} &
    \begin{minipage}[c]{0.45\textwidth}
        \centering
        {\scriptsize $f(\mathbf{x})=\sum_{i=1}^{N} c_i\,(2\hat{P}_i(0)-1)+b$}
    \end{minipage} \\[1em]
    \begin{minipage}[c]{0.54\textwidth}
        \centering
        {\small (a) Single entangled SWAP-test product module ($2k\delta+1$ qubits)}
    \end{minipage} &
    \begin{minipage}[c]{0.45\textwidth}
        \centering
        {\small (b) $N$ modules with a classical linear readout}
    \end{minipage}
    \end{tabular}
    \caption{Modular architecture of the entangled SWAP-test QNN.
        (a)~Product module $\mathcal{M}_i$ with $k$ register pairs, each
        encoding the input $\mathbf{x}$ and a weight vector $\mathbf{w}_{ij}$
        with $U_\phi$ (gray). Each pair is coupled by an \texttt{EffSU2}
        entangler (green) and the $Z$-$XY$ layer formed by $V_Z$
        (blue) and $V_{XY}$ (red), before the shared ancilla performs the
        SWAP test; measuring the ancilla estimates $\hat{P}_i(0)\in[0,1]$ 
        from $N_{\mathrm{shots}}$ shots.
        (b)~The $N$ modules are evaluated in parallel, and their rescaled
        outputs $2\hat{P}_i(0)-1$ are combined linearly with trainable
        coefficients $c_i$ and bias $b$.}
    \label{fig:entangled-swap-arch}
\end{figure*}

\subsection{Measurement Statistics of the Generalized SWAP Test Circuit}
\label{sec:swap_test}

The generalized SWAP test product module (Fig.~\ref{fig:entangled-swap-arch}(a)) consists of an ancilla qubit and $k$ register pairs $(A_i,B_i)$, $i=0,\dots,k-1$, each comprising $2\delta_i$ qubits. Every pair is initialized in $\ket{0}^{\otimes 2\delta_i}$ and prepared by a unitary $U^{(i)}$,

\begin{equation}
  \ket{\Psi_i} = U^{(i)}\ket{0}^{\otimes 2\delta_i}.
  \label{eq:psi-i}
\end{equation}

For classical data, $U^{(i)}$ contains the feature encoding circuits acting on the input register $A_i$ and the weight register $B_i$, optionally followed by a layer that entangles the two registers (for instance the EfficientSU2 block defined in Eq.~\eqref{eq:efficient-su2}); for
quantum data the encoding circuits are omitted.

Tracking the ancilla through the Hadamard, controlled-SWAP, Hadamard sequence gives $P(0)=\tfrac14\bigl\lVert\bigotimes_i\ket{\Psi_i}
+\bigotimes_i\mathrm{SWAP}_i\ket{\Psi_i}\bigr\rVert^2$.
Since each $\mathrm{SWAP}_i$ is Hermitian and unitary and the tensor-product
structure is preserved, this reduces to

\begin{equation}
  P(0)=\frac12\Biggl(1+\prod_{i=0}^{k-1}
  \bra{\Psi_i}\mathrm{SWAP}_i\ket{\Psi_i}\Biggr).
  \label{eq:swap-prob-general}
\end{equation}

Expanding $\ket{\Psi_i}=\sum_{a,b}c^{(i)}_{ab}\ket{a}_{A_i}\ket{b}_{B_i}$ in the computational basis of the bipartition $(A_i,B_i)$ and using that
$\mathrm{SWAP}_i$ exchanges the two register labels, each factor becomes

\begin{equation}
  \bra{\Psi_i}\mathrm{SWAP}_i\ket{\Psi_i}
  =\sum_{a,b}\bigl(c^{(i)}_{ab}\bigr)^{\!*}c^{(i)}_{ba}
  =\mathrm{Tr}\!\bigl(C^{(i)*}C^{(i)}\bigr),
  \label{eq:swap-factor-general}
\end{equation}

where $C^{(i)}$ is the coefficient matrix with entries $c^{(i)}_{ab}$ and $*$ denotes entrywise complex conjugation. Equations~\eqref{eq:swap-prob-general} and \eqref{eq:swap-factor-general} hold whether or not $U^{(i)}$ entangles the two registers.

Without the entangling layer the state factorizes,
$\ket{\Psi_i}=\ket{\phi_i}_{A_i}\ket{\chi_i}_{B_i}$ with
$c^{(i)}_{ab}=\phi^{(i)}_a\chi^{(i)}_b$, and Eq.~\eqref{eq:swap-factor-general} collapses to the squared register overlap,

\begin{equation}
  \bra{\Psi_i}\mathrm{SWAP}_i\ket{\Psi_i}=\lvert\braket{\phi_i|\chi_i}\rvert^2,
  \label{eq:swap-factor-product}
\end{equation}

recovering the product-module activation of Eq.~\eqref{eq:product-module}, which for amplitude encoding equals the squared cosine similarity between the classical input and weight vectors. Each factor lies in $[0,1]$, so the product is non-negative and the ancilla probability is confined to $P(0)\in[\tfrac12,1]$.

With the entangling layer the state no longer factorizes, and the per-module
factor is the expectation value of $\mathrm{SWAP}_i$, an operator with
eigenvalues $\pm1$, in a state that can populate the antisymmetric subspace. It therefore ranges over the full interval $[-1,1]$, the product over modules likewise spans $[-1,1]$, and the ancilla probability covers the entire range
$P(0)\in[0,1]$.

This difference in accessible range has a potential implication for measurement efficiency (see Sec.~\ref{sec:readout-statistics}). The non-entangling construction is pinned to $[\tfrac12,1]$, with its smallest activation sitting exactly at the maximal-variance point, while the entangling construction reaches $P(0)\to0$ and is not confined to the statistically most expensive region.

\subsection{Using parity check instead of controlled SWAP gates}\label{subsec:parity_measurement}

An alternative to the controlled-SWAP module replaces the ancilla-controlled swap by a parity measurement, as commonly used in variational quantum circuits. We treat a single register pair ($k=1$) and then state the general result.

We write the joint state of the input and weight registers as $\ket{\Psi}=\sum_{a,b}c_{ab}\ket{a}_A\ket{b}_B$, with $a,b$ labeling the
computational basis states of the $\delta$-qubit registers and
$\lvert c_{ab}\rvert^2$ their normalized populations, $\sum_{a,b}\lvert c_{ab}\rvert^2=1$. Applying a CNOT from every data qubit to
the ancilla, initialized in $\ket{0}$, writes the total parity into the ancilla,

\begin{equation}
\ket{\Psi}\ket{0}_{\mathrm{anc}}\longrightarrow
  \sum_{a,b}c_{ab}\ket{a}_A\ket{b}_B
  \ket{(\lvert a\rvert+\lvert b\rvert)\bmod 2}_{\mathrm{anc}},
  \label{eq:parity-map}
\end{equation}

where $\lvert a\rvert$ is the Hamming weight of $a$. The ancilla then reads
$\ket{0}$ on the even-parity subspace, so that
$P_{\mathrm{par}}(0)=\sum_{a,b:\,(\lvert a\rvert+\lvert b\rvert)\,\mathrm{even}}
\lvert c_{ab}\rvert^2$. Resolving the parity constraint with
$\delta_{s\bmod 2,\,0}=\tfrac12\bigl(1+(-1)^s\bigr)$ and using normalization
gives

\begin{align}
  P_{\mathrm{par}}(0) &=\frac12\bigl(1+P\bigr) \nonumber\\
  P&\equiv\bra{\Psi}\hat P\ket{\Psi}
  =\sum_{a,b}\lvert c_{ab}\rvert^2(-1)^{\lvert a\rvert+\lvert b\rvert},
  \label{eq:parity-prob}
\end{align}

which is the standard relation between a projective measurement probability and
the expectation value of the associated $\pm1$ observable, here the total parity
$\hat P=Z^{\otimes\delta}\otimes Z^{\otimes\delta}$.

For a product state $\ket{\Psi}=\ket{\phi}_A\ket{\chi}_B$, i.e.\
$c_{ab}=\phi_a\chi_b$, the parity expectation value factorizes,

\begin{align}
  P&=\langle\hat P_A\rangle\,\langle\hat P_B\rangle, \\
  \langle\hat P_A\rangle &=\sum_a\lvert\phi_a\rvert^2(-1)^{\lvert a\rvert},\\
  \langle\hat P_B\rangle&=\sum_b\lvert\chi_b\rvert^2(-1)^{\lvert b\rvert}.
  \label{eq:parity-factorized}
\end{align}

For $k$ independently prepared register pairs the derivation carries through
with the total parity summed over all registers, yielding
\begin{equation}
  P_{\mathrm{par}}(0)=\frac12\Biggl(1+\prod_{i=0}^{k-1}P_i\Biggr),\qquad
  P_i=\sum_{a,b}\lvert c^{(i)}_{ab}\rvert^2(-1)^{\lvert a\rvert+\lvert b\rvert}.
  \label{eq:parity-prob-k}
\end{equation}

This is structurally identical to the SWAP test result of
Eq.~\eqref{eq:swap-prob-general}, with the SWAP expectation value
$\mathrm{Tr}(C^{(i)*}C^{(i)})$ replaced by the parity expectation value $P_i$.

\subsection{Comparing SWAP test and parity check}

The entangling layer construction of Sec.~\ref{sec:swap_test} and the parity-based readout
of Sec.~\ref{subsec:parity_measurement} share the same parametrized state preparation and differ
only in the final readout, the controlled SWAP operations versus the parity measurement. The comparison is therefore between two $\pm 1$ observables on the data registers, read out through the ancilla evaluated for the same joint state
$\ket{\Psi}=\sum_{a,b} c_{ab}\ket{a}_A\ket{b}_B$. Their expectation values read

\begin{equation}
  f_{\mathrm{SWAP}} = \sum_{a,b} c_{ab}^{*}\,c_{ba},
  \qquad
  f_{\mathrm{par}} = \sum_{a,b} |c_{ab}|^{2}\,(-1)^{|a|+|b|}.
  \label{eq:fswap-fpar}
\end{equation}
For the simplest case of one qubit per register ($\delta=1$, $k=1$) these
reduce to

\begin{align}
  f_{\mathrm{SWAP}} &= |c_{00}|^{2} + |c_{11}|^{2} + 2\,\mathrm{Re}(c_{01}^{*}\,c_{10}),
  \label{eq:fswap-d1}\\
  f_{\mathrm{par}}  &= |c_{00}|^{2} + |c_{11}|^{2} - |c_{01}|^{2} - |c_{10}|^{2}.
  \label{eq:fpar-d1}
\end{align}

The two readout schemes probe complementary information about the mismatched sector $\{\ket{01},\ket{10}\}$. The SWAP test enters through the cross term $c_{01}^{*}c_{10}$ and so retains the relative phase between the registers, whereas parity depends only on the populations $|c_{ab}|^{2}$ and discards all
phase information. The two states $(\ket{01}\pm\ket{10})/\sqrt{2}$ have identical
populations, and hence the same parity output, but opposite SWAP outputs, so the SWAP readout resolves a distinction to which parity is blind. Conversely, the SWAP test sees only the real part of the product $c_{01}^{*}c_{10}$, leaving
it blind to the imaginary phase and, because the individual amplitudes enter only through their product, to the population imbalance
$|c_{01}|^{2}-|c_{10}|^{2}$.

The SWAP readout above reveals the relative phase of the mismatched sector, while the parity readout reveals its population imbalance. Both describe fixed observables acting on a fixed state. In a variational model the angles control phases and magnitudes jointly, so the ansatz can partly redistribute information between the two, and the meaningful comparison, with respect to expressivity, is between the function classes $\mathcal{F}_{\mathrm{SWAP}}=\{f_{\mathrm{SWAP}}(x;\vartheta)\}_{\vartheta}$ and $\mathcal{F}_{\mathrm{par}}=\{f_{\mathrm{par}}(x;\vartheta)\}_{\vartheta}$ that the two readouts generate over the input.

In the non-entangling regime the comparison is unambiguous. Without an entangling layer after the state encoding the parity output factorizes as
$P=\braket{\hat P_A}\braket{\hat P_B}$, a product of two scalars fixed separately by the input and the weight register, so the weights can only multiplicatively rescale the single input feature $\braket{\hat P_A(x)}$. The
SWAP overlap $|\braket{\phi(x)|\phi(w)}|^{2}$ instead depends jointly on all amplitudes of both states. Without inter-register entanglement, the parity readout therefore reduces to a single fixed, weight-independent feature of the input, whereas the SWAP readout yields a genuinely weight-dependent function.

With an entangling layer this asymmetry disappears. Both readouts are then expectation values of a $\pm 1$ observable on the same parametrized state, and a sufficiently expressive ansatz can largely compensate for the
choice of observable. For the shallow, structured ans\"atze of practical interest, the residual difference lies in which family of effective weight observables on the input register each readout can realize, and because the SWAP and parity operators have different eigenstructure, the SWAP test
privileging the symmetric two-register subspace and parity weighting the fixed-parity sectors, neither family contains the other in general. Already for single-qubit registers the parity readout can reach effective observables that
the SWAP test cannot, so the SWAP test is not uniformly the more expressive choice once entanglement is present.
Neither readout is therefore uniformly preferable.
As discussed in Sec.~\ref{sec:readout-statistics}, the two readouts differ in accessible range: the parity output reaches $P_{\mathrm{par}}(0)\in[0,1]$, whereas the non-entangling SWAP output is confined to $P(0)\in[\tfrac12,1]$, with its least-informative value at the maximal-variance point.
Each readout privileges complementary information about the joint
state, and the better choice depends on the data, the ansatz, and the register size. This motivates an architecture in which a trainable layer recovers the
information discarded by the bare SWAP readout and lets the model interpolate from the SWAP readout toward a parity‑like readout, which we introduce next.

\subsection{The Z-XY layer}\label{sec:zxy-ansatz}
The analysis of the previous section reveals two blind spots of
the standard SWAP test. Decomposing the SWAP expectation value for a
single register pair into diagonal and off-diagonal contributions,
\begin{equation}
  f_{\mathrm{SWAP}}
  = \underbrace{\sum_{a} |c_{aa}|^{2}}_{\text{matched}}
  + \underbrace{\sum_{a < b}
      2\,\mathrm{Re}(c_{ab}^{*}\, c_{ba})}_{\text{mismatched cross-terms}},
  \label{eq:fswap-decomp}
\end{equation}
we see that all information about differing register contents passes
through the real part of $c_{ab}^{*}\, c_{ba}$. Two types of
information are lost in this projection:
\begin{enumerate}
  \item \emph{Imaginary phase.}
    The $\mathrm{Re}(\cdot)$ projection drops the imaginary
    component, so the SWAP test cannot distinguish positive from
    negative phase shifts.
  \item \emph{Magnitude imbalance.}
    The SWAP test considers the product $c_{ab}^{*}\, c_{ba}$ but not
    the individual populations $|c_{ab}|^{2}$ and $|c_{ba}|^{2}$.
    If $\ket{01}$ is highly populated while $\ket{10}$ is empty, the
    product vanishes.
\end{enumerate}

\begin{figure}[t]
    \centering
    \begin{quantikz}[column sep=0.125cm, row sep=0.125cm]
        \lstick{$\ket{0}$} & & & \gate{H} & & \ctrl{1} & \ldots & \ctrl{4} & \gate{H} & \meter{} \\
        \lstick{$\ket{\phi(x)}_A$} & \qwbundle{\delta} & \gate[wires=2,style={fill=blue!10}]{V_Z(\varphi^{(1)})} & \gate[wires=2,style={fill=red!10}]{V_{XY}(\theta^{(1)})} & & \swap{1} & & & & \rstick[5]{$\times k$} \\
        \lstick{$\ket{\phi(w_{i1})}_B$} & \qwbundle{\delta} & & & & \targX{} & & & & \\
        \setwiretype{n} \ldots & & & & & & \ldots & & & \\
        \lstick{$\ket{\phi(x)}_A$} & \qwbundle{\delta} & \gate[wires=2,style={fill=blue!10}]{V_Z(\varphi^{(k)})} & \gate[wires=2,style={fill=red!10}]{V_{XY}(\theta^{(k)})} & & & & \swap{1} & & \\
        \lstick{$\ket{\phi(w_{ik})}_B$} & \qwbundle{\delta} & & & & & & \targX{} & &
    \end{quantikz}
    \caption{SWAP test module with the Z-XY layer only. Each register pair
    undergoes data encoding, followed by the diagonal
    phase layer $V_Z(\varphi)$
    (\textcolor{blue!60}{blue}) and the inter-register magnitude
    layer $V_{XY}(\theta)$
    (\textcolor{red!60}{red}), before the
    controlled-SWAP and ancilla measurement.}
    \label{fig:swap-module-zxy}
\end{figure}
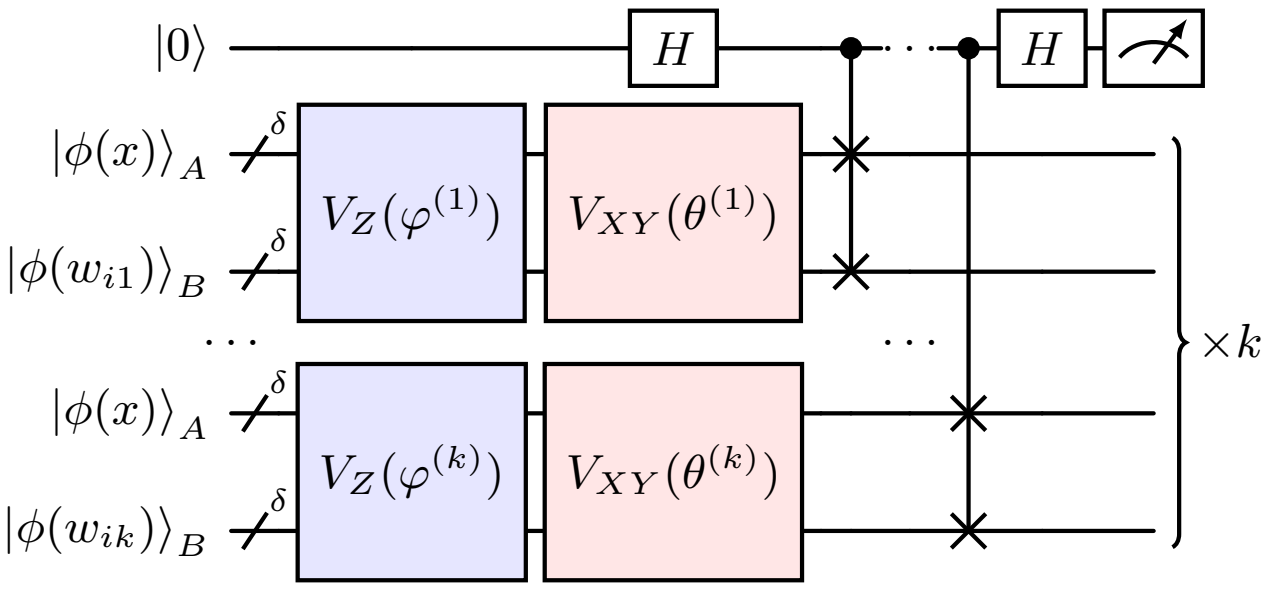

To make both quantities accessible to the readout, we introduce two 
variational layers applied directly before the controlled-SWAP operations 
(Fig.~\ref{fig:swap-module-zxy}): a diagonal phase layer $V_Z$ and a 
magnitude layer $V_{XY}$.

The diagonal layer $V_Z(\varphi)$ addresses the first blind spot by 
applying phase shifts to the computational basis states. For any mismatched 
basis pair $(\ket{ab}, \ket{ba})$, it introduces a relative phase $\Delta_{ab}$, 
transforming the cross-term from $2\,\mathrm{Re}(c_{ab}^* c_{ba})$ to 
$2\,\mathrm{Re}(c_{ab}^* c_{ba}\,e^{i\Delta_{ab}})$. By learning $\varphi$, 
the circuit rotates the imaginary component into the real axis 
without altering state populations.

The magnitude layer $V_{XY}(\theta)$ addresses the second blind spot.
Its generator, $\tfrac{1}{2}(Y \otimes X - X \otimes Y)$, acts only within
$\{\ket{01}, \ket{10}\}$ and leaves $\ket{00}$ and $\ket{11}$ fixed; the resulting
rotation mixes the population asymmetry $|c_{ab}|^2 - |c_{ba}|^2$ into the measurable real cross-term.

Applying both layers yields the modified SWAP observable:
\begin{align}
  f_{\mathrm{hybrid}}
  = \sum_{a} |c_{aa}|^{2}
  + \sum_{a < b} \Bigl[
      &2\,\mathrm{Re}(c_{ab}^{*}\, c_{ba}\, e^{i\Delta_{ab}})\,\cos(2\theta_{ab}) \nonumber \\
      &+ \bigl(|c_{ab}|^{2} - |c_{ba}|^{2}\bigr)\,\sin(2\theta_{ab})
    \Bigr],
  \label{eq:f-hybrid}
\end{align}
derived in Appendix~\ref{app:zxy-derivation}. 
The measured output is the ancilla probability
$P(0)=(1+f_{\mathrm{hybrid}})/2\in[0,1]$, and $\theta_{ab}$ sets the balance between
the two terms: $\theta_{ab} = 0$ recovers the standard SWAP test of
Eq.~\eqref{eq:fswap-decomp} when the $Z$ layer is inactive ($\Delta_{ab} = 0$), while
at $\theta_{ab} = \pi/4$ the phase-dependent term vanishes. The Z-XY layer is motivated by the parity readout of standard VQCs
[Eq.~(9)]. It cannot reproduce parity exactly, because SWAP and
$Z^{\otimes 2\delta}$ have different eigenvalue multiplicities and no
unitary layer can map one onto the other. At $\theta_{ab}=\pi/4$, the
layer instead yields the closest analogue: a diagonal $\pm1$ observable
that, like parity, depends only on populations $\lvert c_{ab}\rvert^2$.


For $\delta=1$, $\Delta_{ab}$ is a single relative phase and Eq.~\eqref{eq:f-hybrid} is exact.
For $\delta > 1$ each pair $(a,b)$ acquires its own $\Delta_{ab}$: a pair that differs at a single
coordinate $k$ still contributes its term with $\theta_{ab} = \theta_k$, but a generic state
is a superposition of pairs that differ at several coordinates, so the equation describes the mechanism
rather than an exact closed form.

The gate connectivity reflects the distinct roles of the two layers:
\begin{enumerate}
  \item \emph{Magnitude layer ($V_{XY}$):} 
    Connections are strictly index-matched ($a_i \leftrightarrow b_i$), so amplitudes mix
    only between states that differ at one coordinate, preserving the feature-wise
    inner-product structure of the perceptron.
  \item \emph{Phase layer ($V_Z$):} $V_Z$ consists of single-qubit $R_z$ rotations and intra-register $ZZ$
    interactions, here arranged as linear chains ($a_i \leftrightarrow a_{i+1}$ and
    $b_i \leftrightarrow b_{i+1}$). Because all diagonal Pauli-$Z$ operations commute, 
    these gates do not affect populations $|c_{ab}|^2$ or cause feature mixing. 
    Instead, the local rotations set the relative phase of each coordinate, and
    the chains allow the relative phase $\Delta_{ab}$ of a feature pair to depend on 
    the state of neighboring qubits.
\end{enumerate}
For a register pair of size $\delta$, $V_{XY}$ applies one CNOT--controlled-$R_y$--CNOT
block per coordinate on disjoint qubit pairs, while $V_Z$ applies $2\delta$ single-qubit rotations and $2(\delta-1)$
nearest-neighbor ZZ gates. The gate count therefore grows linearly in
$\delta$, whereas the logical depth is independent of $\delta$: the
$V_{XY}$ blocks act on disjoint qubit pairs, and the mutually commuting
ZZ gates of each chain can be arranged in two layers.

Notably, the Z-XY layer commutes with the parity observable $\hat{P} = Z^{\otimes 2\delta}$. 
The $Z$ layer acts purely on relative phases, to which parity is insensitive, while 
the $XY$ layer swaps amplitudes only within subspaces of equal Hamming weight 
($\ket{01} \leftrightarrow \ket{10}$). The parity expectation value $f_{\mathrm{par}}$ 
is invariant under the Z-XY layer, which therefore affects only the SWAP readout,
incorporating population-difference information into the cross-term without altering
the underlying parity statistics.

Fig.~\ref{fig:zxy-detailed} shows the explicit circuit for a
$\delta = 2$ subsystem (four qubits: $a_0, a_1$ in register $A$ and
$b_0, b_1$ in register $B$). The phase layer $V_Z$ consists of local
$R_z(\varphi^{A}_m)$ and $R_z(\varphi^{B}_m)$ gates on qubit $m$ of each register, followed by nearest-neighbor $ZZ$ interactions within each register, implemented via CNOT--$R_z$--CNOT sandwiches.
The magnitude layer $V_{XY}$ pairs each qubit in $A$ with its
counterpart in $B$ and applies a CNOT--$CR_y(2\theta)$--CNOT sequence (with the CNOTs controlled by $A_i$ and the rotation controlled by $B_i$),
which realises the $XY$ rotation on the $\{\ket{01},\ket{10}\}$
subspace of each pair.

\begin{figure}[t]
  \centering
  \begin{minipage}{\columnwidth}
    \centering
    \scalebox{0.85}{
      \begin{quantikz}[column sep=0.3cm, row sep=0.3cm]
        \lstick{$\ket{a_0}$} & \gate{R_z(\varphi^A_0)} \gategroup[wires=4,steps=4,style={dashed,rounded corners,fill=blue!5, inner xsep=2pt},background]{} 
                                                       & \ctrl{1} &                              & \ctrl{1} & \\
        \lstick{$\ket{a_1}$} & \gate{R_z(\varphi^A_1)} & \targ{}  & \gate{R_z(\varphi^{A}_{01})} & \targ{}  & \\
        \lstick{$\ket{b_0}$} & \gate{R_z(\varphi^B_0)} & \ctrl{1} &                              & \ctrl{1} & \\
        \lstick{$\ket{b_1}$} & \gate{R_z(\varphi^B_1)} & \targ{}  & \gate{R_z(\varphi^{B}_{01})} & \targ{}  &
      \end{quantikz}
      }\\[0.4em]
    (a) $V_Z(\varphi)$: phase layer
  \end{minipage}\\[1.2em]
  \begin{minipage}{\columnwidth}
    \centering
    \scalebox{0.85}{
    \begin{quantikz}[column sep=0.3cm, row sep=0.3cm]
      \lstick{$\ket{a_0}$} & \ctrl{2} \gategroup[wires=4,steps=6,style={dashed,rounded corners,fill=red!5, inner xsep=2pt},background]{} 
                                      &          & \gate{R_y(2\theta_0)} &                       & \ctrl{2} &          & \\
      \lstick{$\ket{a_1}$} &          & \ctrl{2} &                       & \gate{R_y(2\theta_1)} &          & \ctrl{2} & \\
      \lstick{$\ket{b_0}$} & \targ{}  &          & \ctrl{-2}             &                       & \targ{}  &          & \\
      \lstick{$\ket{b_1}$} &          & \targ{}  &                       & \ctrl{-2}             &          & \targ{}  &
    \end{quantikz}
    }\\[0.4em]
    (b) $V_{XY}(\theta)$: magnitude layer
  \end{minipage}
  \caption{Gate-level decomposition of the Z-XY layer for a
    $\delta=2$ subsystem pair (four qubits).
    (a)~The phase layer $V_Z$ applies local $R_z$ rotations and
    nearest-neighbor $ZZ$ interactions within each register via
    CNOT--$R_z$--CNOT sandwiches.
    (b)~The magnitude layer $V_{XY}$ pairs each qubit in $A$ with its
    counterpart in $B$ via CNOT--$CR_y$--CNOT sequences.
    }
    \label{fig:zxy-detailed}
\end{figure}

\section{Expressivity and shot scaling}\label{sec:numerics}
The theoretical progression developed above presents three distinct hypotheses: 
first, that the $[\frac{1}{2},1]$ bound severely degrades the measurement efficiency of the SWAP tests compared to VQCs; 
second, that inter-register entanglement reduces this bottleneck by extending the output range to $[0,1]$; 
and third, that the Z-XY layer further enhances performance by mitigating the observable's blind spots. 
In the following section, we systematically test these hypotheses across standard classification benchmarks under finite-shot conditions.


\subsection{Experimental setup}
\label{sec:experimental-setup}


We evaluate all architectures on two benchmark families under binary classification settings.
We consider the Iris dataset \cite{kelly_home_2024}, a standard real-world benchmark with four classical features ($d = 4$),
focusing on discriminating between \emph{Iris versicolor} and \emph{Iris virginica}, which we empirically found to be the most challenging binary classification task in this dataset.
The second benchmark family is the $n$-spiral dataset, which is a synthetic dataset designed to test non-linear classification expressivity of models~\cite{Dhar2010}. 
We generate binary datasets of spiral orders $N_r \in \{1, 2, 3\}$, where $N_r$ specifies the number of full revolutions around the origin. 
For each class ($\pm 1$), $N_s = 1000$ samples are generated according to:
\begin{equation}
  \vec{x}_i^\pm = \begin{pmatrix}
    \pm r_i \sin(\theta_i) + \epsilon_x \\
    \pm r_i \cos(\theta_i) + \epsilon_y
  \end{pmatrix},
  \label{eq:spiral_def}
\end{equation}
where $r_i = 0.1\,\theta_i$ defines the radial distance, $\theta_i = 2\pi N_r (i / N_s)$ for $i = 1, \dots, N_s$, 
and $\epsilon_x, \epsilon_y \sim \mathcal{N}(0, 0.04^2)$ represent independent Gaussian noise. 
Since amplitude encoding normalizes state vectors ($\lVert\ket{\phi}\rVert = 1$), 
direction-only encodings discard the radial magnitude $\lVert\vec{x}\rVert$, which carries critical discriminative information.
Therefore, we augmented each two-dimensional spiral input with its Euclidean norm $\lVert\vec{x}\rVert$ 
as a third feature.
All architectures receive the same input, augmented with a constant unit feature that implements the bias term of the two-register architectures (Sec.~\ref{sec:swap-qnn})
Therefore, the encoded vector has $d+1$ values, five for Iris ($d=4$) and four for the spiral ($d=3$). For amplitude encoding, the vector is zero-padded to the next power of two.

All circuits are implemented in \texttt{PyTorch} using batched complex tensor operations, enabling GPU-accelerated simulation and caching of fixed data-encoding unitaries. 
To systematically model finite-shot statistics, we evaluate each circuit under finite shot budgets $N_{\mathrm{shots}} \in \{2^6, 2^{10}, 2^{14}, \infty\}$. 
Both training and inference are performed under the same shot budget, with the infinite-shot limit ($N_{\mathrm{shots}} \to \infty$) corresponding to exact statevector evaluation. We quantify shot efficiency by the ratio of test accuracy to the number of shots per circuit (accuracy per shot). Architectures are then compared through their shot scaling, where one is more shot-efficient if it reaches a given accuracy with fewer shots.
Models are trained and evaluated using 5-fold cross-validation, with the mean accuracy and standard deviation reported for each configuration.
In each forward pass, the exact theoretical measurement probability $P(0)$ is computed from the statevector and subsequently corrupted by simulated readout shot noise:
\begin{equation}
  \hat{P}(0) = \frac{k}{N_{\mathrm{shots}}}, \qquad k \sim \mathrm{Binomial}\bigl(N_{\mathrm{shots}}, P(0)\bigr).
  \label{eq:shot-sampling}
\end{equation}
In the infinite-shot limit ($N_{\mathrm{shots}} \to \infty$), $\hat{P}(0)$ reduces to the exact statevector probability $P(0)$.

Gradients are computed by backpropagating through the analytical circuit graph evaluated on the noisy forward estimate $\hat{P}(0)$. 
This avoids the heavy simulation overhead of classical parameter-shift sampling while ensuring that parameter updates are driven by the noisy forward predictions.
This setup isolates the impact of readout shot noise from the variance of stochastic gradient estimators, 
while still capturing the degradation of training performance under finite shots.

The training procedure uses the Adam optimizer with a learning rate of $0.1$ and no minibatching, training for $10^{4}$ epochs per fold.
For the SWAP-family models, the output of Eq.~\eqref{eq:swap-qnn-output}
is used as the classifier logit.
To make a fair comparison with the VQC-family models, we
add a classical affine head to the parity expectation,
\begin{equation}
  z_{\mathrm{VQC}}(x)=\alpha f_{\mathrm{VQC}}(x;\theta)+\beta,
  \label{eq:vqc-logit}
\end{equation}
with scale $\alpha$ and offset $\beta$.
This unifies the output conventions for optimization of the binary cross-entropy with logits loss (log-loss), 
obtained by applying the sigmoid function to the logit.
Model parameters are initialized randomly from a standard normal distribution.

\subsection{Measurement statistics of SWAP test-based QNNs}

\begin{figure*}[!ht]
    \centering
    \includegraphics[width=\textwidth]{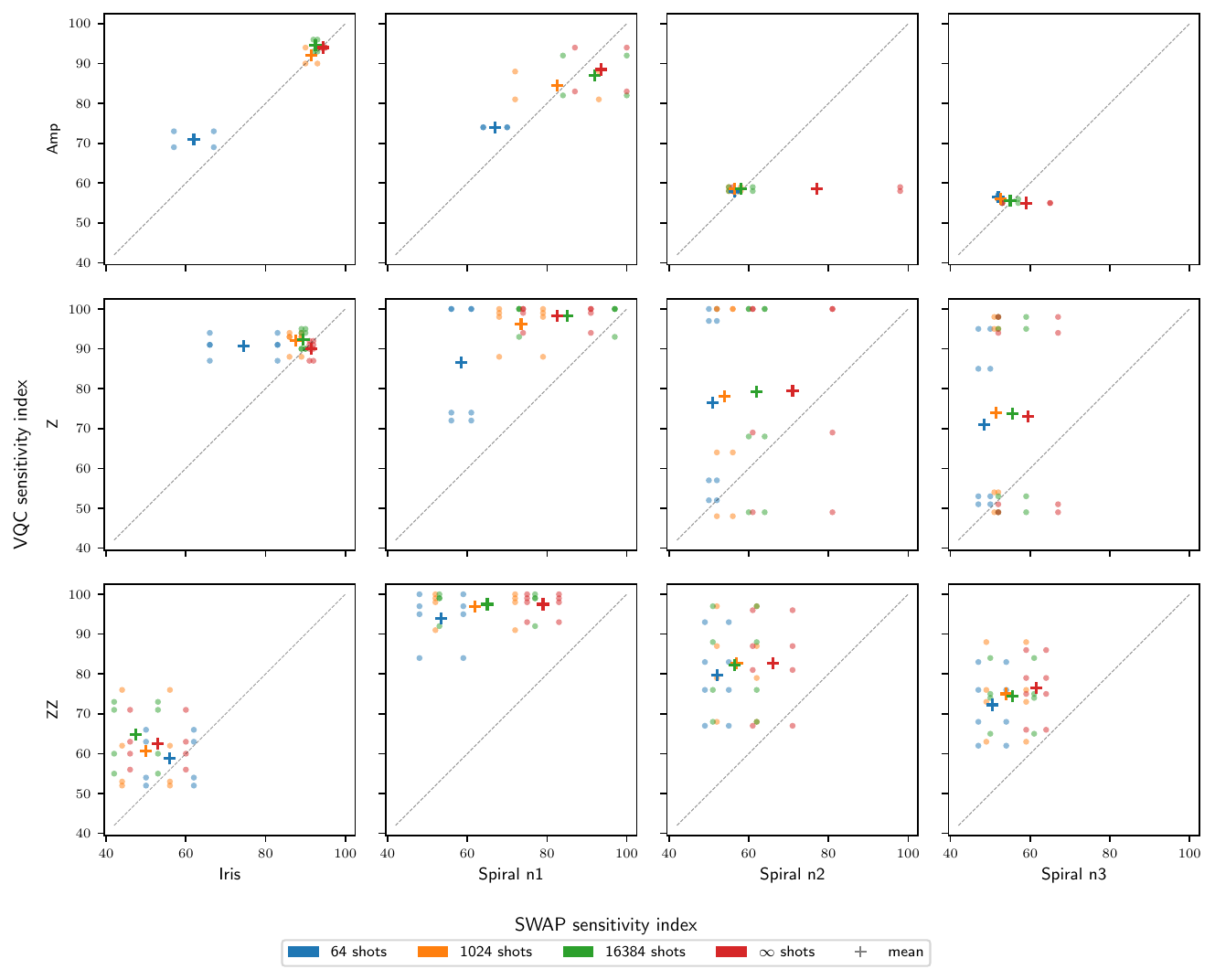}
    \caption{Classification accuracy comparison between SWAP test (x-axis) and VQC (y-axis) architectures across feature encodings (rows) and datasets (columns).
    Semi-transparent points compare 5-fold mean accuracy for individual configuration pairs under each shot budget; cross markers (+) show the per-budget mean.
    The dashed bisector line indicates equal performance.}
    \label{fig:swap-vs-vqc}
\end{figure*}

We begin by evaluating the baseline SWAP test architecture against standard single-register VQCs with \texttt{RealAmplitudes} and \texttt{EfficientSU2} ans\"atze and parity readout, measuring all qubits. 
Figure~\ref{fig:swap-vs-vqc} displays the pairwise accuracy comparison across all three feature encodings (rows) and the four benchmark datasets (columns) for shot budgets $N_{\mathrm{shots}} \in \{2^6, 2^{10}, 2^{14}, \infty\}$. 
In each panel, semi-transparent markers depict individual configuration pairs in an all-to-all comparison to illustrate the full distribution of performance across architectures and hyperparameter settings, while cross markers denote the overall mean for each shot regime. 
Points above the dashed diagonal line indicate that the VQC outperforms the bare SWAP test.

The results confirm the observation of Sec.~\ref{sec:swap_test}, for which the SWAP test architectures are expected to suffer from shot scaling issues.
Across all datasets and encodings, points corresponding to low-to-moderate shot budgets ($2^6$ and $2^{10}$) cluster substantially above the diagonal, demonstrating that VQCs reach competitive accuracy with far fewer measurements. This is also evident in terms of variance, as mean points fluctuate more widely on the x-axis (SWAP) than on the y-axis (VQC).
In the low-shot regime ($N_{\mathrm{shots}} = 2^6$), the bare SWAP test often collapses toward chance performance, with accuracies between $45\%$ and $70\%$ in most configurations as detailed in Table~\ref{tab:all-results} of Appendix~\ref{app:all-results}, whereas VQCs retain a higher accuracy on most tasks, reaching $90\%$ or more for several configurations of the $Z$ and $ZZ$ encodings.
Notably, under amplitude encoding as in~\cite{Pastorello2024}, the SWAP test exhibits slightly better infinite-shot accuracy compared to VQCs under the same encoding.

Increasing the number of modules $N$ and product factors $k$ yields modest performance gains in the asymptotic limit, particularly under entangling $ZZ$ feature maps (Table~\ref{tab:all-results}). 
As analyzed in detail in Appendix~\ref{app:Nk-discriminability}, increasing $k$ noticeably improves the shot scaling trajectory, which motivates considering multi-module configurations such as $N=4, k=4$. 
However, this structural scaling fails to resolve the finite-shot bottleneck: in the low-shot regime ($N_{\mathrm{shots}} = 2^6$), accuracy remains far from its asymptotic value, typically between $45\%$ and $70\%$, and close to chance level under $ZZ$ encoding.
Furthermore, on higher-order spiral tasks, SWAP models remain limited in accuracy even with infinite shots (at or below $\sim 70\%$ under $ZZ$ encoding), whereas multi-layer VQCs exceed $90\%$ under $Z$ encoding and reach $79\%$--$96\%$ under $ZZ$ encoding. 

\begin{figure*}[!ht]
  \centering
  \includegraphics[width=\textwidth]{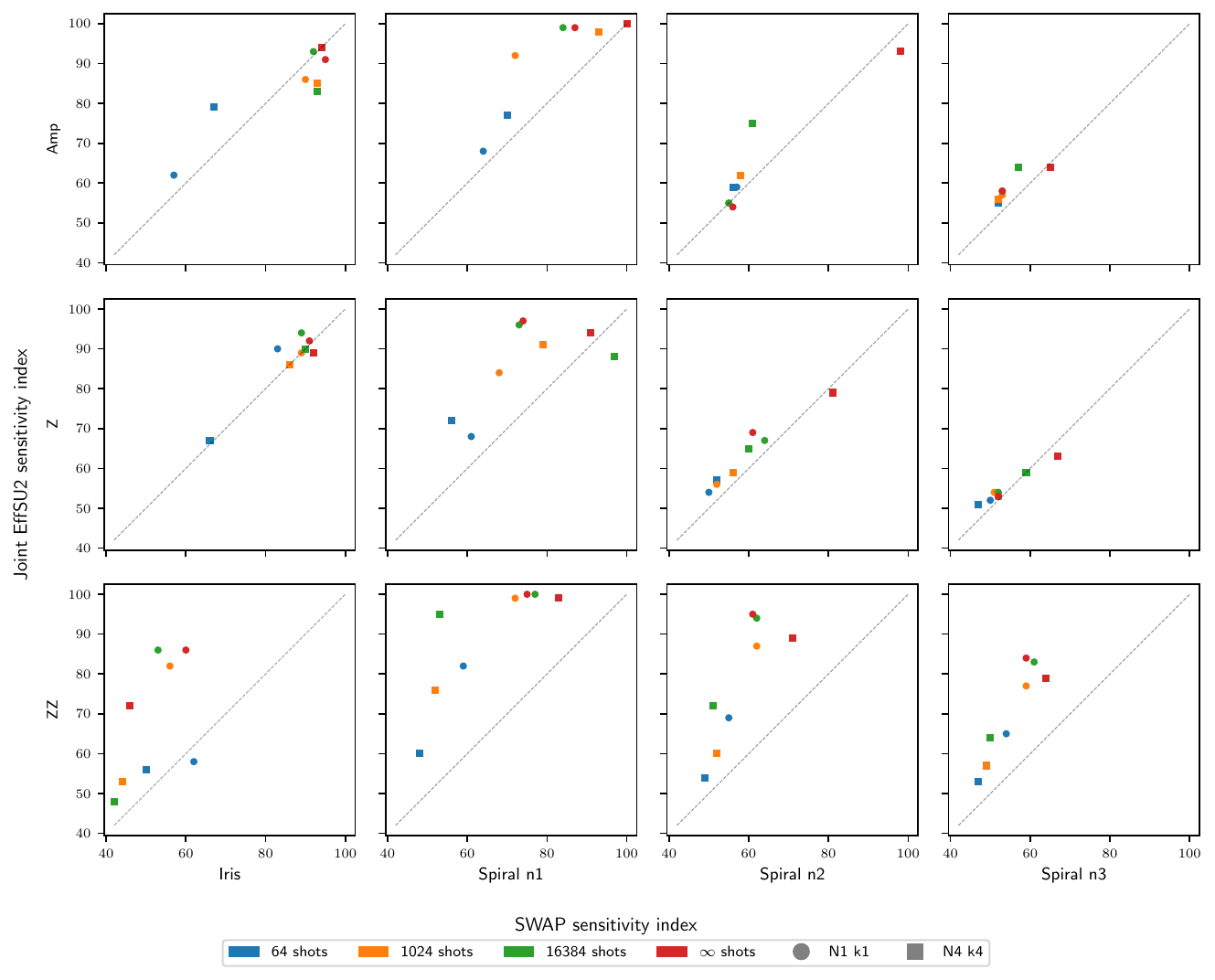}
    \caption{Classification accuracy comparison between SWAP (x-axis) and Joint EffSU2 (y-axis) across feature encodings (rows) and datasets (columns).
    Semi-transparent points compare 5-fold mean accuracy for individual configuration pairs under each shot budget; cross markers (+) show the per-budget mean.
    The dashed bisector line indicates equal performance.}
  \label{fig:swap-vs-joint-effsu2}
\end{figure*}

The sensitivity-index ($d'$) analysis in Appendix~\ref{app:Nk-discriminability} confirms that the low-shot bottleneck is not caused by a suboptimal decision thresholds or optimizer failure, but is a measurement-efficiency issue caused by the bounded $[\frac{1}{2}, 1]$ output range.

Furthermore, comparing the two VQC baselines (Table~\ref{tab:all-results}), \texttt{EfficientSU2} outperforms \texttt{RealAmplitudes} across the spiral configurations, indicating that complex-valued state preparations are advantageous for resolving those non-linear spiral boundaries. This empirical advantage motivates using \texttt{EfficientSU2} as the entangling baseline for the entangled SWAP-test architecture investigated next.

\subsection{Improving the SWAP test output range}

To test whether eliminating the $[\frac{1}{2}, 1]$ bound mitigates the measurement bottleneck, 
we evaluated the entangled SWAP-test architecture in which the input and weight registers are entangled by a joint \texttt{EfficientSU2} unitary 
prior to the controlled-SWAP operations; we denote this architecture \emph{Joint EffSU2} throughout, following Table~\ref{tab:all-results}. This unitary is an \texttt{EfficientSU2} block acting on all $2\delta$ qubits of a register pair, applied after the two feature maps and before the controlled swaps, and is the only element that couples the two registers. As established in Sec.~\ref{sec:swap_test}, 
cross-register entanglement populates the antisymmetric subspace, extending the accessible ancilla probability to the full range $P(0) \in [0, 1]$. 
Figure~\ref{fig:swap-vs-joint-effsu2} compares the classification accuracy of the bare SWAP test on the x-axis 
against Joint EffSU2 on the y-axis across all configurations and shot budgets.

The empirical results show a significant improvement in accuracy for the same number of shots. 
The majority of points and mean cross-markers lie above the diagonal line, 
indicating that the Joint EffSU2 architecture outperforms the SWAP test across nearly all datasets and encodings at finite shot budgets.
Expressivity is also improved, which is evident for the $ZZ$-encoded tasks, 
where even the infinite-shot points lie above the bisector.

\begin{figure*}[!ht]
    \centering
    \includegraphics[width=\textwidth]{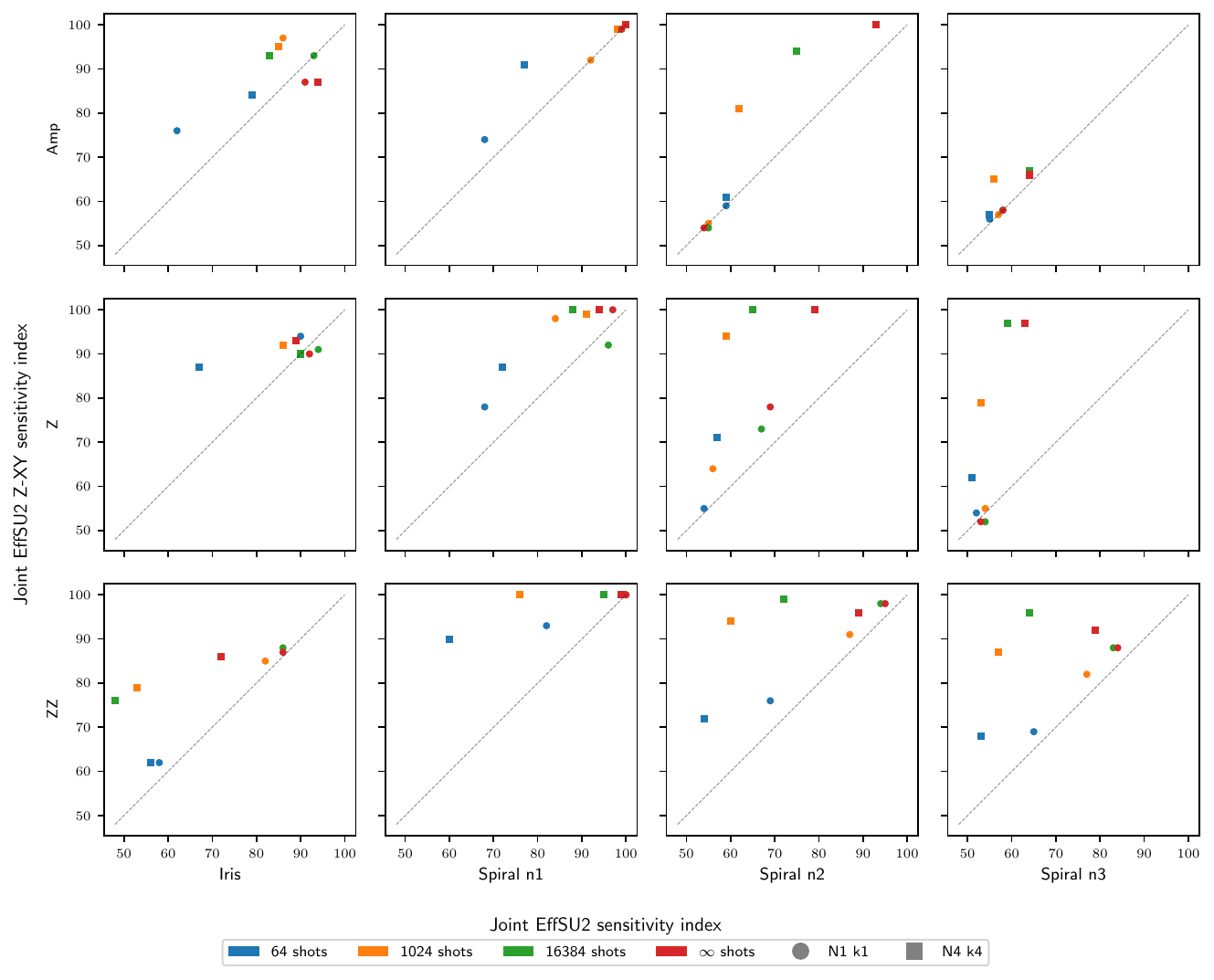}
    \caption{Classification accuracy comparison between Joint EffSU2 (x-axis) and Joint EffSU2 Z-XY (y-axis) across feature encodings (rows) and datasets (columns).
    Semi-transparent points compare 5-fold mean accuracy for individual configuration pairs under each shot budget; cross markers (+) show the per-budget mean.
    The dashed bisector line indicates equal performance.}
    \label{fig:joint_effsu2_vs_joint_effsu2_zxy}
\end{figure*}

By expanding the output range to the full $[0,1]$ (Sec.~\ref{sec:readout-statistics}), the Joint EffSU2 architecture shows considerably enhanced robustness to finite-shot noise. 
As reported in Table~\ref{tab:all-results}, on the Iris dataset with amplitude encoding, 
Joint EffSU2 with $N=4, k=4$ reaches $79\%$ accuracy at only $2^6$ shots (compared to $67\%$ for SWAP), 
converging to $94\%$ as shot budgets increase. 
The improvement is even more marked on the spiral benchmarks. 
Under amplitude encoding on Spiral $n1$, Joint EffSU2 with $N=1, k=1$ achieves $92\%$ accuracy at $2^{10}$ shots and $99\%$ at $2^{14}$ shots, 
whereas SWAP stops at $72\%$ and $84\%$. On the complex Spiral $n2$ and $n3$ tasks under $ZZ$ encoding, 
Joint EffSU2 with $N=4, k=4$ lifts asymptotic accuracy from $71\%$ to $89\%$ and from $64\%$ to $79\%$, respectively. 
These results are consistent with the benefit of enabling the full $[0,1]$ output range via inter-register entanglement, 
noting that the joint architecture also introduces additional trainable parameters.
We also trained the same architecture with the shallower \texttt{RealAmplitudes} entangler (\emph{Joint RealAmpl} in Table~\ref{tab:all-results}).
Consistently with the VQC comparison above, it is a few points less accurate than Joint EffSU2 on average.

\subsection{Interpolating toward a parity‑like readout with the Z‑XY layer}

\begin{figure*}[!t]
  \centering
  \includegraphics[width=\textwidth]{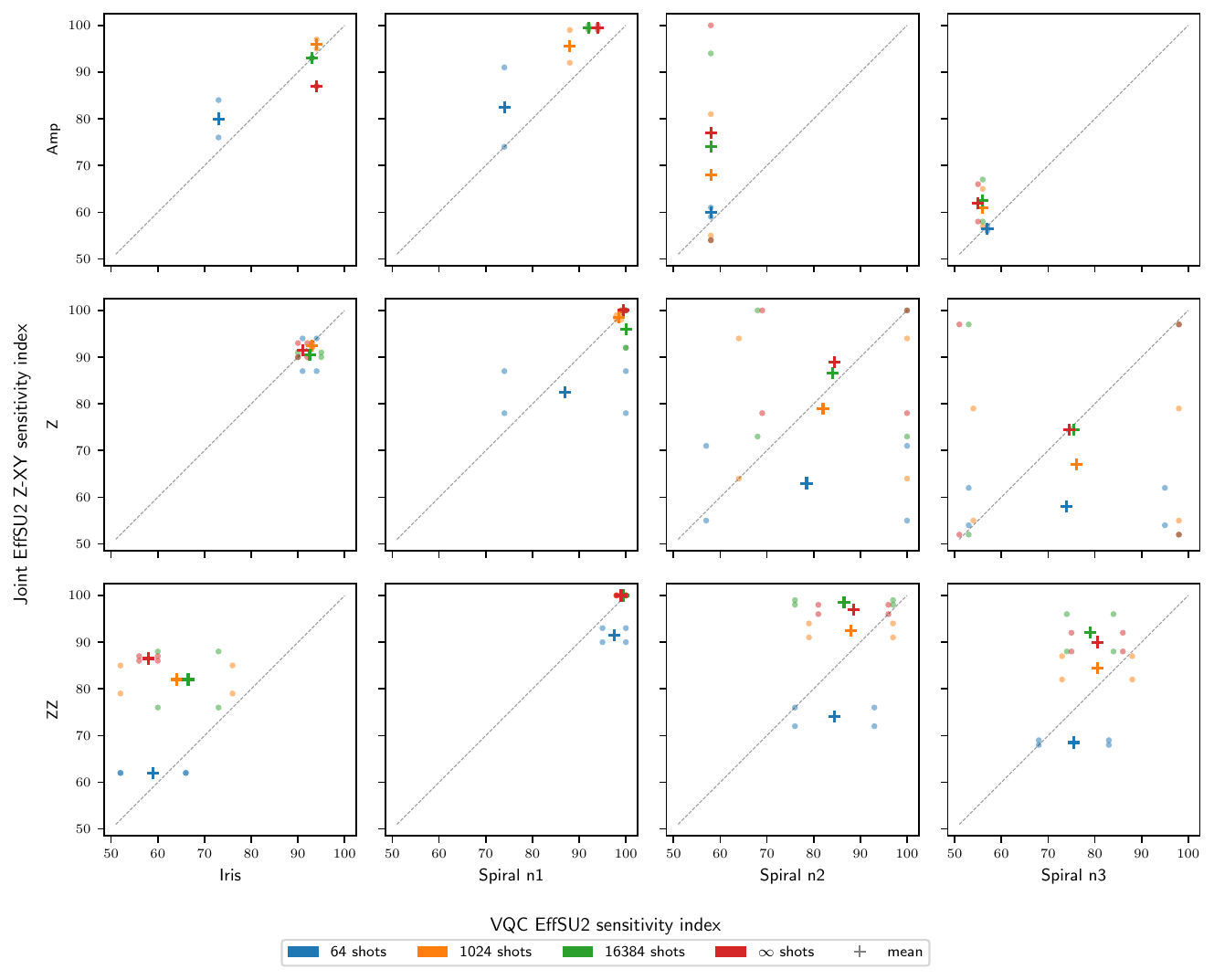}
  \caption{Classification accuracy comparison between VQC EffSU2 (x-axis) and Joint EffSU2 Z-XY (y-axis) across feature encodings (rows) and datasets (columns).
    Semi-transparent points compare 5-fold mean accuracy for individual configuration pairs under each shot budget; cross markers (+) show the per-budget mean.
    The dashed bisector line indicates equal performance.}
  \label{fig:vqc_effsu2_vs_joint_effsu2_zxy}
\end{figure*}

Although Joint EffSU2 mitigates shot noise by populating the antisymmetric subspace, 
it operates as an unconstrained entangling layer treating the two registers as a monolithic system.
We examine whether incorporating the targeted Z-XY layer (Sec.~\ref{sec:zxy-ansatz}) provides any performance boost.
Figure~\ref{fig:joint_effsu2_vs_joint_effsu2_zxy} compares Joint EffSU2 on the x-axis against Joint EffSU2 Z-XY on the y-axis, 
across matching $N$ and $k$ configurations and shot budgets.

The resulting scatter distributions demonstrate consistent gains across nearly all datasets and encodings, 
with data points and mean cross-markers clustering distinctly above the bisector line.
On the Iris dataset (Table~\ref{tab:all-results}), adding Z-XY improves low-shot accuracy.
Under amplitude encoding with $N=1, k=1$, accuracy at $2^6$ shots increases from $62\%$ to $76\%$, 
while for $N=4, k=4$ it reaches $84\%$ at $2^6$ shots and $95\%$ at $2^{10}$ shots.
On the challenging Spiral $n2$ task under $ZZ$ encoding, Joint EffSU2 Z-XY attains $94\%$ accuracy 
already at $2^{10}$ shots and converges to $96\%$ at infinite shots, compared to $60\%$ and $89\%$ for Joint EffSU2 alone.
On Spiral $n3$, the infinite-shot accuracy increases from $79\%$ to $92\%$.
We also tested the Z-XY layer on its own, without the entangler (\emph{Joint Z-XY} in Table~\ref{tab:all-results}). It improves accuracy over SWAP across most matched configuration pairs, and using both couplings together beats either coupling by itself.
These results indicate that structuring the observable in this way provides an effective inductive bias that complements generic variational layers.

\subsection{Comparing with existing VQC ans\"atze}

Finally, we test the complete entangled SWAP-test architecture, Joint EffSU2 Z-XY, against the standard \texttt{EfficientSU2} VQC (VQC EffSU2) with parity output.  
Figure~\ref{fig:vqc_effsu2_vs_joint_effsu2_zxy} plots the VQC accuracy on the x-axis against the entangled SWAP-test architecture on the y-axis
across all encodings and benchmark datasets, with a point for all configuration pairs.

The entangled SWAP-test architecture matches, and in several cases surpasses, the accuracy performance of standard VQCs. 
Data points align closely along the dashed bisector line ($y \approx x$), with several configurations lying above it. 
Specifically, in the infinite-shot limit, the entangled SWAP-test model with $N=4, k=4$ matches or outperforms the VQC for most of the considered datasets and encodings, 
demonstrating the effectiveness of the entangled SWAP-test approach.
As recorded in Table~\ref{tab:all-results}, 
on the Iris dataset under amplitude encoding, the entangled SWAP-test model with $N=4, k=4$ delivers $84\%$--$95\%$ accuracy across all shot regimes, 
comparable to VQC EffSU2 with 1 repetition ($73\%$--$94\%$) and outperforming it at low shot budgets. On the Spiral $n3$ benchmark with $ZZ$ encoding, 
the entangled SWAP-test model attains $68\%$ accuracy at $2^6$ shots and converges to $92\%$ in the infinite-shot limit,
whereas VQC EffSU2 with 4 repetitions reaches only $86\%$ asymptotically. 
These results suggest that pairing inter-register entanglement with targeted observable engineering may enable perceptron-inspired architectures to approach the performance of standard VQCs while preserving the structural interpretability of the SWAP test.


\section{Discussion}\label{sec:discussion}


The numerical results in Sec.~\ref{sec:numerics} show a fundamental trade-off in QNN design with the SWAP-test-based architectures, which is the tension between classical inductive bias and quantum measurement efficiency. 
Despite preserving the classical geometric interpretation, the separable structure of the dot product comes at an inherent physical cost: the ancilla measurement probability is confined to $P(0) \in [\frac{1}{2}, 1]$ (Eq.~\eqref{eq:swap-range}), so that typical small-overlap inputs sit at $P(0)\approx 1/2$, where the binomial sampling variance is maximal (Sec.~\ref{sec:readout-statistics}). 
As confirmed by the sensitivity-index ($d'$) analysis in Appendix~\ref{app:Nk-discriminability}, this constitutes a signal-to-noise limitation that increasing $N$ and $k$ does not remove. 
In addition, rescaling the ancilla probability to a bipolar output $\hat{y} = 2\hat{P}(0) - 1$ multiplies the estimator variance by four. 
Nevertheless, the behavior with $k$ is notable. At fixed $N$, larger $k$ improves the shot-scaling trajectory even though products of independent random overlaps would tend to concentrate near zero, suggesting that learned representations produce more favorable class-conditional separation rather than a generic reduction in product-estimator variance.
However, overcoming the variance bottleneck without abandoning the two-register feature--weight architecture requires entangling the registers so that the ancilla probability can access the full range $[0, 1]$. 
This opens a design choice between two architectural paradigms: standard single-register VQCs that achieve full dynamic range at the cost of geometric interpretability, and two-register SWAP models that retain feature--weight comparisons but suffer from measurement penalties.

\subsection{Observable engineering versus black-box variational layers}
Standard single-register VQCs perform a parameterized unitary that rotates the encoded state before measuring a fixed parity observable. 
While this strategy accesses the full expectation range $[-1, 1]$, it discards the explicit feature--weight comparison of the perceptron, which reduces interpretability of how individual parameters interact with specific features.

The entangled SWAP-test architecture provides a path to enlarge the probability range to $[0, 1]$ while maintaining the structural advantages of the two-register architecture.
Rather than treating inter-register coupling as an arbitrary black box, the Z-XY layer (Sec.~\ref{sec:zxy-ansatz}) is built to address the two blind spots of the SWAP observable, which are blindness to relative complex phases and to population imbalances across registers.
The diagonal $V_Z$ layer rotates imaginary cross-terms into the measurable real axis, while the inter-register $V_{XY}$ rotation mixes population imbalances into the cross-term.
Through the angle $\theta_{ab}$ in Eq.~\eqref{eq:f-hybrid}, the Z-XY layer interpolates between the overlap readout ($\theta_{ab} = 0$) and a population-only output ($\theta_{ab} = \pi/4$).
This keeps the two-register architecture with its coordinate-wise feature--weight structure, similarly to a perceptron, while approaching the measurement efficiency of parity-based VQCs.
However, the entangled SWAP-test architecture introduces additional complexity through inter-register operations, which increases the circuit overhead, raising the question of whether this sample-efficiency gain justifies the physical hardware cost.

\subsection{Circuit resources versus shot budget}
\label{sec:discussion-hardware-tradeoffs}
The architectures considered here distribute hardware resources differently across qubit count, circuit depth, and shot budgets (see Appendix~\ref{app:resource-scalings} for logical scalings and Table~\ref{tab:all-results} for transpiled metrics on the IBM Nighthawk r1 backend). 
Single-register VQCs require the fewest qubits ($\delta$ qubits) and achieve the lowest compiled two-qubit gate counts using native $CX$ ladders. 
In contrast, SWAP-based architectures require $2k\delta + 1$ qubits, and their Fredkin gates transpile to $10\,CZ$ gates each on superconducting processors~\cite{Nagies2025d}, as they are not native to those architectures. On platforms where the SWAP test is native, such as photonic~\cite{Fiorentino2005,Kang2019,Baldazzi2024} and trapped-ion~\cite{Linke2018,Nguyen2021} devices, this decomposition cost is not present.
While the direct-overlap alternative (Appendix~\ref{app:direct-overlap}) also accesses $[0,1]$ with half the qubits, its compute--uncompute structure negates the possibility of inter-register interactions and doubles the circuit depth. Moreover, it relies on an all-zeros projective measurement across all $\delta$ qubits, which scales unfavorably under physical readout noise as $(1 - \epsilon_{\mathrm{meas}})^\delta$, while the single-ancilla SWAP readout localizes measurement errors to a single qubit.
The depth convention in Appendix~\ref{app:resource-scalings} parallelizes encoding blocks on disjoint register pairs, so increasing $k$ does not increase encoding depth, though the shared-ancilla Fredkin chain introduces a depth term scaling with $k$.

The tradeoffs between these approaches are reflected in the numerical results in Sec.~\ref{sec:numerics} and Table~\ref{tab:all-results}, which illustrate the fundamental tension in variational quantum algorithms between circuit depth and measurement requirements~\cite{cerezo_variational_2021}. 
While deep circuits are prone to accumulated gate errors and decoherence, shallow circuits with reduced dynamic ranges require impractically large shot budgets to resolve class boundaries clearly.
For the original SWAP architectures, finite-shot noise causes accuracy to drop to chance level under small shot budgets, requiring more than $N_{\mathrm{shots}} = 2^{14}$ to match asymptotic performance. 
Investing additional two-qubit gate depth into the Z-XY layer enables reliable training and classification with up to two orders of magnitude fewer shots at matched accuracy.
Since effective circuit depth and hardware infidelity is dominated by two-qubit entangling operations, the choice of parameterized ansatz needs to balance the expressivity it provides relative to its two-qubit gate overhead.

\subsection{Ansatz selection and phase expressivity}
\label{sec:discussion-expressivity}
The choice of ansatz should be guided by both hardware constraints and target dataset geometry. 
Among the hardware-efficient circuits considered here, \texttt{RealAmplitudes} is the more restricted baseline, since it limits the prepared state to real amplitudes, using only $R_y$ rotations.
In contrast, \texttt{EfficientSU2} introduces a second rotation axis ($R_z$), enabling arbitrary single-qubit operations and generating complex amplitudes.
Importantly, this extra expressivity doubles the number of single-qubit parameters but leaves the count of two-qubit $CX$ gates strictly unchanged. 
Since the main sources of circuit depth and noise on near-term hardware are due to two-qubit gates, this representational capacity comes with only minimal overhead.
For the benchmark tasks in Sec.~\ref{sec:numerics}, \texttt{EfficientSU2} shows that its extra flexibility systematically improves accuracy over \texttt{RealAmplitudes}, particularly on the higher-order spiral benchmarks ($n2$ and $n3$) under $ZZ$ encoding. 
This empirical advantage explains why \texttt{EfficientSU2} was selected as the entangling baseline for the entangled SWAP-test architecture, where the diagonal $V_Z$ layer of the Z-XY layer further leverages these phase degrees of freedom by rotating previously inaccessible phases into the measurement observable.

\subsection{Classical training and quantum deployment}
\label{sec:discussion-classical-deployment}
Under amplitude encoding, the considered SWAP test architecture maintains a 1:1 correspondence with classical neural networks. Unlike traditional variational circuits, where mapping classical parameters requires solving state-preparation or compilation problems, the original SWAP test formulation computes an exact algebraic dot product, which product modules generalize to polynomial NNs~\cite{Pastorello2024, Nagies2025d}. Since the classical surrogate matches the quantum circuit's underlying operation, the weight parameters $w$ can be trained offline classically, bypassing quantum simulation entirely, and the resulting model can be deployed directly on quantum hardware for inference. This structure aligns naturally into the broader quantum warm-start and pre-training frameworks~\cite{egger_warmstarting_2021, dborin_matrix_2022}.

For our entangled SWAP-test Z-XY architecture, this strategy can be used as a warm-start for future work. Classically pre-trained weights can directly initialize the weight register state $\ket{\phi(w)}_B$, while setting the inter-register Z-XY layer to the identity ($\theta=0, \varphi=0$). Under this initialization, the quantum model exactly reproduces the pre-trained classical decision boundary and the quantum training can then be restricted to fine-tuning the Z-XY parameters, aiming to improve performance by increasing the dynamic range of the readout, and adding interactions beyond the classical model.

\section{Conclusions}\label{sec:conclusion}
In this work, we investigated the measurement efficiency of quantum neural network architectures, 
showing that finite shot budgets represent a practical bottleneck that can limit model performance well before asymptotic expressivity limits.
While quantum perceptron models based on the SWAP test offer a clear analogy to classical polynomial networks~\cite{livni_computational_2014,Pastorello2024,Nagies2025d}, 
their separable register structure confines the ancilla measurement probability to $P(0) \in [\frac{1}{2}, 1]$. 
This restriction places the small-overlap outputs at $P(0)=1/2$, the maximal-variance point (Sec.~\ref{sec:readout-statistics}), while classical post-processing rescales the output to $[-1, 1]$ which multiplies the estimator variance by four. 
As shown by our sensitivity-index analysis in Appendix~\ref{app:Nk-discriminability}, this penalty is a fundamental signal-to-noise limitation.
Scaling the number of modules $N$ and product factors $k$ increases the class separation, but it cannot overcome the low-shot variance floor.

To address this bottleneck without discarding the two-register feature--weight inductive bias, we introduced an entangled SWAP-test architecture that entangles the registers prior to readout. 
Employing a cross-register unitary allows the joint state to overcome the product-state constraint $\langle\mathrm{SWAP}\rangle\geq 0$, extending the expectation value to $[-1, 1]$ and the ancilla measurement probability $P(0) = (1+\langle\mathrm{SWAP}\rangle)/2$ from $[1/2, 1]$ to the full range $[0, 1]$. 
This dynamic range expansion allows moving away from the maximal-variance point $P(0) = 0.5$, sustaining higher accuracy with limited shot budgets. 
In particular, the Z-XY layer makes the relative phase and population imbalance between the two registers visible to the SWAP readout while keeping its couplings local to each register pair, and interpolates via $\theta_{ab}$ between the overlap readout ($\theta_{ab} = 0$) and population-only (parity-like) output ($\theta_{ab} = \pi/4$).
Furthermore, relying on a single ancilla measurement, the entangled SWAP-test architecture avoids the exponential readout error degradation $(1-\epsilon_{\mathrm{meas}})^\delta$ inherent to multi-qubit direct state measurements. Our comparative evaluation of compiled hardware resources reveals that the entangled SWAP-test architecture trades circuit depth and two-qubit gate count for a reduction of up to two orders of magnitude in required measurement shots. 

Beyond shot efficiency, an important architectural advantage of this framework is the compatibility with classical training and quantum deployment. 
For the original architecture, weights can be trained classically as a polynomial network and used directly on quantum hardware for inference via the standard SWAP test, bypassing quantum optimization. 
For the entangled SWAP-test model, this enables a principled classical warm-start strategy: the weight register can be initialized from classical training, leaving only the shallow inter-register adapter to be fine-tuned on quantum hardware to break the separable variance bound and exploit non-classical correlations.
Future work will focus on investigating the advantages of the entangled SWAP-test approach in this warm-start scenario, and experimental verification on physical quantum processors under realistic device noise.

Overall, these findings suggest that measurement efficiency has a crucial role in quantum machine learning. Targeted observable engineering, as shown by the entangled SWAP-test architecture, thus emerges as a practical approach for reducing shot requirements on near-term hardware while preserving inductive bias to design expressive quantum neural networks.

\section*{Code Availability}
Code and data used in this work are available at \url{https://github.com/emiliantolo/swap-test-qnn}.

\begin{acknowledgments}
The authors are solely responsible for the content of this publication.  
E.T. was supported by the MUR National Recovery and Resilience Plan (PNRR) M4C1I4.1, 
funded by the European Union under NextGenerationEU. S.N. acknowledges funding by the German Federal Ministry of Research, Technology and Space under the funding reference number 13N16437.
Views and opinions expressed are however those of the author(s) only 
and do not necessarily reflect those of the European Union or The European Research Executive Agency. 
Neither the European Union nor the granting authority can be held responsible for them.
This work has benefited from Q@TN, the joint lab
between University of Trento, FBK—Fondazione Bruno
Kessler, INFN—National Institute for Nuclear Physics,
and CNR—National Research Council. We acknowledge
support by Provincia Autonoma di Trento.
\end{acknowledgments}

\appendix
\section{Direct overlap circuit}\label{app:direct-overlap}
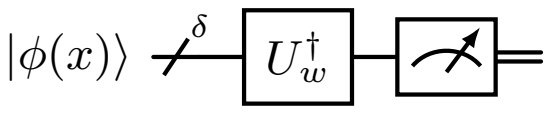
\begin{figure}[b]
  \centering
  \begin{minipage}{\columnwidth}
    \centering
    \begin{quantikz}[column sep=0.3cm, row sep=0.4cm]
        \lstick{$\ket{\phi(x)}$} & \qwbundle{\delta} & \gate{U_{w}^{\dagger}} & \meter{} & \setwiretype{c}
    \end{quantikz}
  \end{minipage}
  \caption{
    Direct overlap circuit.
    }
    \label{fig:overlap-module}
\end{figure}

An alternative to the SWAP test for estimating the state overlap
$|\braket{\phi(x)|\phi(w)}|^{2}$ is the \emph{direct overlap} circuit,
shown in Fig.~\ref{fig:overlap-module}. Rather than using an ancilla
qubit and controlled-SWAP operations, the direct overlap method prepares
the input state $\ket{\phi(x)}$ and then applies the inverse of the
weight preparation unitary, $U_{w}^{\dagger}$, 
assuming $U_w\ket{0\dots0} = \ket{\phi(w)}$. 
The probability of measuring the all-zeros bitstring 
on the resulting register gives the squared overlap directly:
\begin{equation}
  P(0\ldots 0) = |\braket{\phi(x)|\phi(w)}|^{2}.
\end{equation}

The direct overlap method has a variance advantage over the SWAP test.
For a finite number of shots $N_{\mathrm{shots}}$,
the sample mean estimator for the overlap $\hat{s} = \hat{p}_{0 \dots 0}$ has an empirical probability bounded in $[0,1]$ giving the estimator a standard binomial variance:
\begin{equation}
  \Delta_{\mathrm{over}}^{2} = \frac{s(1-s)}{N_{\mathrm{shots}}}.
\end{equation}
In contrast, the SWAP test measures a single ancilla qubit
with probability $p_0 = (1 + s)/2 \in [1/2, 1]$. 
The associated rescaled overlap estimator $\hat{s} = 2\hat{p}_0 - 1$,
has a variance of
\begin{equation}
  \Delta_{\mathrm{SWAP}}^{2} = 4\,\frac{p_0(1-p_0)}{N_{\mathrm{shots}}} = \frac{(1 + s)(1 - s)}{N_{\mathrm{shots}}}.
\end{equation}
Consequently, the ratio of variances is
\begin{equation}
  \frac{\Delta_{\mathrm{SWAP}}^{2}}{\Delta_{\mathrm{over}}^{2}}
  \;=\;
  \frac{1 + s}{s}
  \;\geq\; 2.
  \label{eq:var-ratio-general}
\end{equation}
For $0<s<1$ the ratio lies in $[2,\infty)$ and approaches its lower bound $2$ as $s\to1$.
This variance advantage comes at the cost of requiring multi-qubit
measurement (all $\delta$ qubits) 
rather than single-qubit measurement of the ancilla, 
and a doubled circuit depth due to the compute-uncompute structure.
Furthermore, while single-ancilla SWAP readout is subject to measurement errors on only one qubit, 
the all-zeros projector $\ket{0}\!\bra{0}^{\otimes \delta}$ required for direct overlap 
scales under independent physical readout error rate $\epsilon_{\mathrm{meas}}$ as $(1-\epsilon_{\mathrm{meas}})^\delta$, 
increasing its sensitivity to readout noise as the register size grows.

\section{Derivation of the Z-XY observable}\label{app:zxy-derivation}
We first derive Eq.~\eqref{eq:f-hybrid} for a single register pair with $\delta = 1$ 
(one qubit per register), where the action is confined to the $2 \times 2$ mismatched 
subspace $\{\ket{01}, \ket{10}\}$. We then discuss registers with $\delta > 1$ qubits.

\subsection{Single-qubit registers ($\delta = 1$)}
\label{sec:delta1}

Consider the joint state of registers $A$ and $B$:
\begin{equation}
  \ket{\Psi} = c_{00}\ket{00} + c_{01}\ket{01} + c_{10}\ket{10} + c_{11}\ket{11},
\end{equation}
where $\sum_{a,b}|c_{ab}|^{2} = 1$. 
The SWAP expectation value isolates the symmetric and cross-term components (as in Eq.~\eqref{eq:fswap-d1}):
\begin{equation}
  f_{\mathrm{SWAP}} = |c_{00}|^{2} + |c_{11}|^{2} + 2\,\mathrm{Re}(c_{01}^{*}\, c_{10}).
  \label{eq:fswap-delta1}
\end{equation}

The diagonal phase layer $V_Z$ applies local phases $\alpha = c_{01}\,e^{i\varphi_{01}}$ 
and $\beta = c_{10}\,e^{i\varphi_{10}}$. Defining the relative phase $\Delta \equiv \varphi_{10} - \varphi_{01}$, 
the cross-term transforms as:
\begin{equation}
  \alpha^{*}\beta = c_{01}^{*}\,c_{10}\,e^{i\Delta}.
\end{equation}
The matched states $\ket{00}$ and $\ket{11}$ acquire phases that cancel in the modulus squared $|c_{aa}|^2$.

The $XY$ layer acts on the mismatched subspace $\{\ket{01}, \ket{10}\}$, rotating the amplitude vector:
\begin{align}
  \begin{pmatrix} c'_{01} \\ c'_{10} \end{pmatrix} 
  &= \begin{pmatrix} \cos\theta & -\sin\theta \\ \sin\theta & \cos\theta \end{pmatrix}
     \begin{pmatrix} \alpha \\ \beta \end{pmatrix} \nonumber \\
  &= \begin{pmatrix} \alpha\cos\theta - \beta\sin\theta \\ \alpha\sin\theta + \beta\cos\theta \end{pmatrix}.
\end{align}
The rotation matches the gate-level decomposition of Fig.~\ref{fig:zxy-detailed}.

The SWAP expectation value of the transformed state is 
$f_{\mathrm{hybrid}} = |c_{00}|^{2} + |c_{11}|^{2} + 2\,\mathrm{Re}({c'_{01}}^{*}\, c'_{10})$. 
Expanding the cross-term yields:
\begin{align}
  {c'_{01}}^{*}\, c'_{10} 
  = \bigl(\alpha^{*}\cos\theta - \beta^{*}\sin\theta\bigr)\bigl(\alpha\sin\theta + \beta\cos\theta\bigr) \nonumber \\
  = +\tfrac{1}{2}\bigl(|\alpha|^{2} - |\beta|^{2}\bigr)\sin 2\theta + \alpha^{*}\beta\,\cos^{2}\!\theta - (\alpha^{*}\beta)^{*}\sin^{2}\!\theta.
\end{align}
Identifying $|\alpha|^{2} = |c_{01}|^{2}$, $|\beta|^{2} = |c_{10}|^{2}$, 
and $\mathrm{Re}(z\cos^{2}\!\theta - z^{*}\sin^{2}\!\theta) = \mathrm{Re}(z)\cos 2\theta$, 
taking the real part gives the final hybrid observable:
\begin{align}
  f_{\mathrm{hybrid}}
  = |c_{00}|^{2} + |c_{11}|^{2}
  + 2\,\mathrm{Re}(c_{01}^{*}\,c_{10}\,e^{i\Delta})\,\cos 2\theta \nonumber \\
  + \bigl(|c_{01}|^{2} - |c_{10}|^{2}\bigr)\,\sin 2\theta.
  \label{eq:f-hybrid-derived}
\end{align}

\subsection{Multi-qubit registers ($\delta > 1$)}
\label{sec:deltaN}

For $\delta$-qubit registers the SWAP expectation value is
$f_{\mathrm{SWAP}} = \sum_{a} |c_{aa}|^{2} + 2\sum_{a < b} \mathrm{Re}(c_{ab}^* c_{ba})$.
Because the SWAP test and $V_{XY}$ factorize over the aligned qubit pairs $(a_i, b_i)$,
both can be described one coordinate at a time.

Since $V_Z$ is diagonal, it preserves every population $|c_{ab}|^{2}$ and acts only on the
interference terms: assigning a phase $e^{i\Phi(a,b)}$ to each basis state shifts
$c_{ab}^{*} c_{ba}$ by $\Delta_{ab} \equiv \Phi(b,a) - \Phi(a,b)$, and phases common to
$\ket{ab}$ and $\ket{ba}$ cancel in $\Delta_{ab}$.

The layer $V_{XY} = \bigotimes_{i=1}^\delta V_{XY}^{(i)}(\theta_i)$ acts on each pair $(a_i, b_i)$
as the identity on matched bits ($00$ and $11$) and as a rotation with angle $\theta_i$ on
mismatched bits ($01$ and $10$). For a pair of basis states that agree at every coordinate
except $k$, the cross-term therefore transforms as in Eq.~\eqref{eq:f-hybrid-derived} with
$\theta_{ab}=\theta_{k}$, so the sum is exact whenever only such pairs are populated.
For a generic state, pairs that differ at several coordinates are also populated: the rotations map such a pair
onto the $2^{n}$ states obtained by exchanging the register entries at any subset of the $n$ mismatched
coordinates, only two of which are $\ket{ab}$ and $\ket{ba}$. The others carry amplitude from both
$c_{ab}$ and $c_{ba}$, so the two-level derivation no longer applies.
For $\delta>1$ the equation therefore describes the mechanism rather than the full readout.
At $\theta_k=\pi/4$, however, $V_{XY}$ makes the readout depend on populations only, for any $\delta$.

\section{Scaling with $N, k$ and output discriminability}\label{app:Nk-discriminability}

\begin{figure*}[t]
    \centering
    \includegraphics[width=\textwidth]{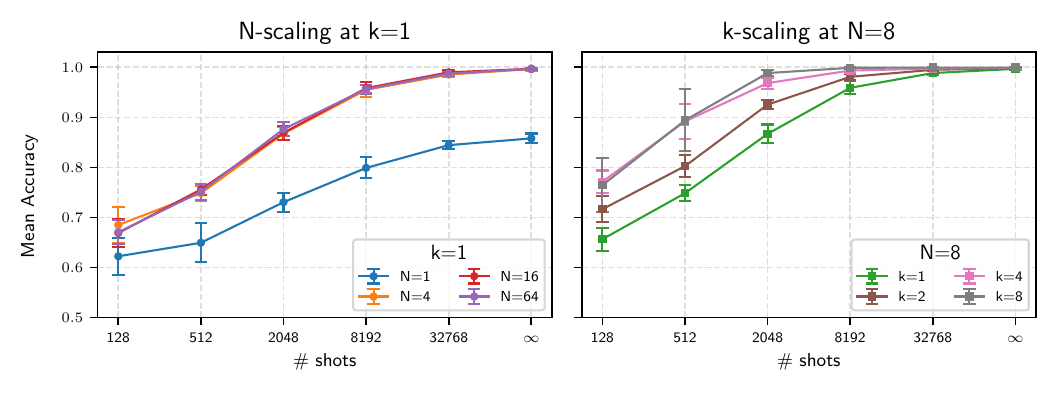}
    \caption{Classification accuracy scaling of the baseline SWAP test architecture as a function of the number of shots for the spiral $n1$ dataset under amplitude encoding. 
    Each curve corresponds to a specific configuration of the number of modules $N$ and product factors $k$. 
    Results show the mean and standard deviation across 5-fold cross-validation.}
    \label{fig:Nk-scaling}
\end{figure*}

We investigate the effect of the number of modules $N$ and product factors $k$ on the baseline SWAP test architecture.
Figure~\ref{fig:Nk-scaling} presents the classification accuracy as a function of the number of shots for the spiral $n1$ dataset under amplitude encoding across 5-fold cross-validation. 
Increasing $N$ while keeping $k=1$ has little effect on finite-shot scaling: curves for $N>1$ are nearly identical and reach high accuracy with infinite shots, whereas $N=1$ saturates near 85\%. 
On the other hand, increasing $k$ at fixed $N=8$ noticeably improves the shot scaling trajectory.
At $2^7$ shots, accuracy increases from roughly 65\% for $k=1$ to over 75\% for $k=4$. This observation motivates considering multi-module configurations, such as $N=4, k=4$, in our comparative benchmarks.

\begin{figure*}[t]
    \centering
    \includegraphics[width=\textwidth]{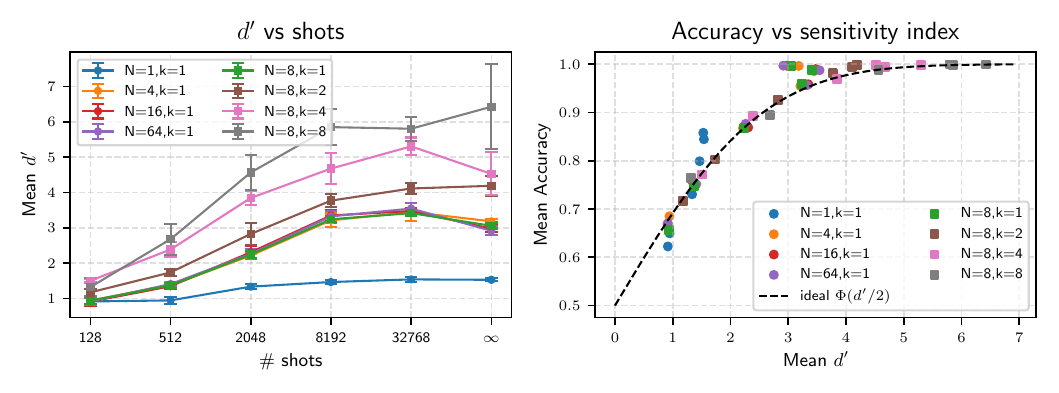}
    \caption{Sensitivity index $d'$ as a function of the number of shots for the spiral $n1$ dataset under amplitude encoding (left).
    Mean accuracy versus mean $d'$ for each configuration, with the dashed line representing the theoretical optimal observer curve $\Phi(d'/2)$ (right).
    Results show the mean and standard deviation across 5-fold cross-validation.}
    \label{fig:dprime-scaling}
\end{figure*}

To decouple class separability from the choice of classification threshold, we analyze the class-conditional output distributions using the sensitivity index $d'$~\cite{stanislaw_calculation_1999,hastie_elements_2009}:
\begin{equation}
  d' = \frac{|\mu_+ - \mu_-|}{\sqrt{\frac{1}{2}(\sigma_+^2 + \sigma_-^2)}},
  \label{eq:d-prime}
\end{equation}
where $\mu_\pm$ and $\sigma_\pm^2$ are the empirical means and variances over the test folds of the positive and negative classes distribution of the model logit outputs $z(x)$. $d'$ quantifies the standardized mean difference between the positive and negative class outputs, 
which isolates the signal-to-noise ratio, allowing us to track how finite-shot noise affects the separability at low shot counts, regardless of any fixed decision threshold.

Figure~\ref{fig:dprime-scaling}~(left) plots $d'$ as a function of the number of shots. Similar to the accuracy scaling, larger values of $k$ yield higher $d'$, confirming that product factors improve the separability of the output distributions. Again, for $N>1$ with fixed $k=1$, the curves are nearly identical, while $N=1, k=1$ remains structurally bottlenecked.

To determine whether the decision threshold limits classification performance, Figure~\ref{fig:dprime-scaling}~(right) compares empirical accuracy against the theoretical optimal observer curve, defined as $\Phi(d'/2)$, where $\Phi$ is the standard normal cumulative distribution function~\cite{stanislaw_calculation_1999,hastie_elements_2009}. The majority of empirical points lie on or slightly above the ideal Gaussian curve. This is consistent with an optimization process that does not fail at low shot counts. 
The accuracy degradation is consistent with finite-shot sampling variance, amplified by the bounded $[\frac{1}{2}, 1]$ output range, rather than a suboptimal decision boundary. 
Empirical points lying above the curve reflect the bounded nature of the SWAP test output,
whose tails overlap less than Gaussians, yielding improved empirical accuracy.

\section{Full results table}
\label{app:all-results}

In Table~\ref{tab:all-results}, we present the full results for all ansatz and encoding combinations, 
including the joint architectures. 

\begin{table*}[t]
    \centering
    \caption{Comparison of QNN Ans\"atze across data encodings and configurations.
    \emph{Ansatz} names the architecture family: \emph{SWAP} is the baseline SWAP test,
    \emph{Joint X} is the two-register architecture coupled by \emph{X}, \emph{VQC X}
    is a single-register VQC with ansatz \emph{X}, and \emph{Overlap} is the direct-overlap
    circuit. \emph{Enc} is the data encoding, and
    \emph{Conf} the configuration: the number of modules $N$ and product factors $k$ for
    the two-register and joint architectures, and the number of repetitions for the VQCs.
    \emph{num qbit}, \emph{num param}, \emph{depth} and \emph{2qbg} give the logical qubit
    count, the number of trainable parameters, the compiled circuit depth and the number
    of two-qubit gates, with the contribution of the encoding in brackets.
    \emph{acc} is the mean test accuracy over 5-fold cross-validation at the shot counts
    listed in the column header.}
    \label{tab:all-results}
    \renewcommand{\arraystretch}{1.2}
    \fontsize{6pt}{7.2pt}\selectfont
    \setlength{\tabcolsep}{1.3pt}
    \begin{ruledtabular}
    \begin{tabular}{lll|rrrrr|rrrrr|r|r}
    \textbf{Ansatz} & \textbf{Enc} & \textbf{Conf} & 
    \multicolumn{5}{c|}{\textbf{\shortstack{\textbf{Iris} \\ (real-world)}}} & 
    \multicolumn{5}{c|}{\textbf{\shortstack{\textbf{Spiral} \\ (n1)}}} & 
    \multicolumn{1}{c|}{\textbf{\shortstack{\textbf{Spiral} \\ (n2)}}} & 
    \multicolumn{1}{c}{\textbf{\shortstack{\textbf{Spiral} \\ (n3)}}}\\
    & & & \sizecell & \perfcell & \sizecell & \perfcell & \perfcell & \perfcell \\
    \hline\hline
    SWAP & Amp & N1 k1 & 7 & 7 & 117[24] & 45[7] & 57-90-92-95 & 5 & 6 & 62[8] & 20[1] & 64-72-84-87 & 57-55-55-56 & 52-53-53-53 \\
    SWAP & Amp & N4 k4 & 25 & 85 & 389[26] & 212[25] & 67-93-93-94 & 17 & 69 & 235[8] & 104[4] & 70-93-100-100 & 56-58-61-98 & 52-52-57-65 \\
    \hline
    SWAP & Z & N1 k1 & 11 & 7 & 139[3] & 52[0] & 83-89-89-91 & 9 & 6 & 112[3] & 40[0] & 61-68-73-74 & 50-52-64-61 & 50-51-52-52 \\
    SWAP & Z & N4 k4 & 41 & 85 & 616[3] & 265[0] & 66-86-90-92 & 33 & 69 & 475[3] & 198[0] & 56-79-97-91 & 52-56-60-81 & 47-52-59-67 \\
    \hline
    SWAP & ZZ & N1 k1 & 11 & 7 & 237[89] & 126[29] & 62-56-53-60 & 9 & 6 & 173[56] & 83[18] & 59-72-77-75 & 55-62-62-61 & 54-59-61-59 \\
    SWAP & ZZ & N4 k4 & 41 & 85 & 745[97] & 578[117] & 50-44-42-46 & 33 & 69 & 565[62] & 384[70] & 48-52-53-83 & 49-52-51-71 & 47-49-50-64 \\
    \hline\hline
    Overlap & Amp & N1 k1 & 3 & 7 & 46[25] & 12[6] & 72-93-94-95 & 2 & 6 & 11[8] & 2[1] & 62-86-87-87 & 56-54-53-54 & 52-53-53-52 \\
    Overlap & Amp & N4 k4 & 12 & 85 & 53[27] & 50[25] & 89-93-94-94 & 8 & 69 & 12[8] & 8[4] & 85-99-100-100 & 58-70-91-99 & 56-60-63-66 \\
    \hline
    Overlap & Z & N1 k1 & 5 & 7 & 6[3] & 0[0] & 92-88-90-91 & 4 & 6 & 6[3] & 0[0] & 65-74-74-74 & 62-64-65-63 & 51-52-53-52 \\
    Overlap & Z & N4 k4 & 20 & 85 & 6[3] & 0[0] & 84-88-90-86 & 16 & 69 & 6[3] & 0[0] & 82-94-96-94 & 60-74-87-87 & 53-60-73-76 \\
    \hline
    Overlap & ZZ & N1 k1 & 5 & 7 & 167[88] & 55[29] & 60-58-59-63 & 4 & 6 & 103[55] & 33[18] & 73-80-83-80 & 64-65-64-64 & 57-60-61-60 \\
    Overlap & ZZ & N4 k4 & 20 & 85 & 182[96] & 223[117] & 44-42-49-46 & 16 & 69 & 118[64] & 130[70] & 51-70-84-85 & 51-62-73-74 & 48-56-63-65 \\
    \hline\hline
    VQC RealAmpl & Amp & 1 reps & 3 & 8 & 48[25] & 12[7] & 69-90-96-94 & 2 & 6 & 20[8] & 2[1] & 74-81-82-83 & 58-59-59-59 & 56-56-55-55 \\
    \hline
    VQC RealAmpl & Z & 1 reps & 5 & 12 & 57[3] & 19[0] & 87-88-90-87 & 4 & 10 & 41[3] & 12[0] & 72-88-93-94 & 52-48-49-49 & 51-49-49-49 \\
    VQC RealAmpl & Z & 4 reps & 5 & 27 & 170[3] & 69[0] & 91-94-94-91 & 4 & 22 & 126[3] & 45[0] & 100-100-100-100 & 97-100-100-100 & 85-95-95-94 \\
    \hline
    VQC RealAmpl & ZZ & 1 reps & 5 & 12 & 148[89] & 51[29] & 63-62-71-71 & 4 & 10 & 87[55] & 29[18] & 84-91-92-93 & 67-68-68-67 & 62-63-65-66 \\
    VQC RealAmpl & ZZ & 4 reps & 5 & 27 & 261[88] & 100[29] & 54-53-55-63 & 4 & 22 & 178[55] & 65[18] & 97-99-99-99 & 83-87-88-87 & 76-76-75-79 \\
    \hline\hline
    VQC EffSU2 & Amp & 1 reps & 3 & 14 & 51[24] & 12[7] & 73-94-93-94 & 2 & 10 & 23[8] & 2[1] & 74-88-92-94 & 58-58-58-58 & 57-56-56-55 \\
    \hline
    VQC EffSU2 & Z & 1 reps & 5 & 22 & 59[3] & 19[0] & 94-93-90-90 & 4 & 18 & 43[3] & 12[0] & 74-98-100-99 & 57-64-68-69 & 53-54-53-51 \\
    VQC EffSU2 & Z & 4 reps & 5 & 52 & 186[3] & 68[0] & 91-93-95-92 & 4 & 42 & 138[3] & 45[0] & 100-99-100-100 & 100-100-100-100 & 95-98-98-98 \\
    \hline
    VQC EffSU2 & ZZ & 1 reps & 5 & 22 & 151[89] & 51[29] & 66-76-73-60 & 4 & 18 & 88[55] & 29[18] & 95-98-99-98 & 76-79-76-81 & 68-73-74-75 \\
    VQC EffSU2 & ZZ & 4 reps & 5 & 52 & 278[89] & 100[29] & 52-52-60-56 & 4 & 42 & 189[55] & 65[18] & 100-100-100-100 & 93-97-97-96 & 83-88-84-86 \\
    \hline\hline
    Joint RealAmpl & Amp & N1 k1 & 7 & 19 & 180[24] & 78[7] & 70-90-95-95 & 5 & 14 & 92[8] & 32[1] & 64-82-97-98 & 57-52-50-50 & 53-56-58-57 \\
    Joint RealAmpl & Amp & N4 k4 & 25 & 277 & 467[27] & 341[25] & 80-85-93-95 & 17 & 197 & 279[8] & 153[4] & 79-97-100-100 & 59-64-77-93 & 54-57-64-63 \\
    \hline
    Joint RealAmpl & Z & N1 k1 & 11 & 27 & 317[3] & 168[0] & 81-90-95-94 & 9 & 22 & 229[3] & 110[0] & 65-80-95-97 & 53-53-61-64 & 51-54-54-53 \\
    Joint RealAmpl & Z & N4 k4 & 41 & 405 & 815[3] & 742[0] & 51-69-84-92 & 33 & 325 & 617[3] & 482[0] & 61-79-93-89 & 50-55-60-66 & 51-53-58-60 \\
    \hline
    Joint RealAmpl & ZZ & N1 k1 & 11 & 27 & 432[88] & 233[29] & 54-79-78-77 & 9 & 22 & 304[55] & 147[18] & 75-96-96-99 & 64-78-85-83 & 58-71-77-76 \\
    Joint RealAmpl & ZZ & N4 k4 & 41 & 405 & 942[95] & 1022[117] & 47-47-50-49 & 33 & 325 & 702[62] & 645[71] & 55-65-78-96 & 52-56-61-79 & 50-53-57-71 \\
    \hline\hline
    Joint EffSU2 & Amp & N1 k1 & 7 & 31 & 185[25] & 78[6] & 62-86-93-91 & 5 & 22 & 99[8] & 32[1] & 68-92-99-99 & 59-55-55-54 & 55-57-58-58 \\
    Joint EffSU2 & Amp & N4 k4 & 25 & 469 & 480[27] & 342[24] & 79-85-83-94 & 17 & 325 & 286[8] & 154[4] & 77-98-100-100 & 59-62-75-93 & 55-56-64-64 \\
    \hline
    Joint EffSU2 & Z & N1 k1 & 11 & 47 & 323[3] & 168[0] & 90-89-94-92 & 9 & 38 & 232[3] & 109[0] & 68-84-96-97 & 54-56-67-69 & 52-54-54-53 \\
    Joint EffSU2 & Z & N4 k4 & 41 & 725 & 818[3] & 744[0] & 67-86-90-89 & 33 & 581 & 620[3] & 481[0] & 72-91-88-94 & 57-59-65-79 & 51-53-59-63 \\
    \hline
    Joint EffSU2 & ZZ & N1 k1 & 11 & 47 & 443[88] & 234[29] & 58-82-86-86 & 9 & 38 & 309[55] & 147[18] & 82-99-100-100 & 69-87-94-95 & 65-77-83-84 \\
    Joint EffSU2 & ZZ & N4 k4 & 41 & 725 & 948[97] & 1023[118] & 56-53-48-72 & 33 & 581 & 716[64] & 648[70] & 60-76-95-99 & 54-60-72-89 & 53-57-64-79 \\
    \hline\hline
    Joint Z-XY & Amp & N1 k1 & 7 & 20 & 161[24] & 64[6] & 71-92-92-95 & 5 & 14 & 82[8] & 28[1] & 67-81-93-95 & 58-59-54-54 & 54-56-57-58 \\
    Joint Z-XY & Amp & N4 k4 & 25 & 293 & 470[28] & 309[25] & 67-91-95-93 & 17 & 197 & 287[8] & 156[4] & 73-91-99-100 & 57-65-78-93 & 53-57-64-64 \\
    \hline
    Joint Z-XY & Z & N1 k1 & 11 & 30 & 186[3] & 87[0] & 83-90-91-94 & 9 & 24 & 137[3] & 62[0] & 65-78-87-89 & 54-57-62-61 & 52-52-52-47 \\
    Joint Z-XY & Z & N4 k4 & 41 & 453 & 697[3] & 430[0] & 68-83-90-92 & 33 & 357 & 492[3] & 334[0] & 70-88-96-94 & 55-57-71-76 & 53-53-59-60 \\
    \hline
    Joint Z-XY & ZZ & N1 k1 & 11 & 30 & 303[90] & 162[29] & 58-59-66-70 & 9 & 24 & 191[54] & 105[18] & 73-92-95-100 & 64-78-83-84 & 60-70-73-76 \\
    Joint Z-XY & ZZ & N4 k4 & 41 & 453 & 800[97] & 762[116] & 42-55-52-56 & 33 & 357 & 611[61] & 506[69] & 61-72-81-94 & 55-58-63-72 & 51-55-57-66 \\
    \hline\hline
    Joint EffSU2 Z-XY & Amp & N1 k1 & 7 & 44 & 233[24] & 96[6] & 76-97-93-87 & 5 & 30 & 118[8] & 38[1] & 74-92-99-99 & 59-55-54-54 & 56-57-58-58 \\
    Joint EffSU2 Z-XY & Amp & N4 k4 & 25 & 677 & 1175[26] & 1114[26] & 84-95-93-87 & 17 & 453 & 613[8] & 484[4] & 91-99-100-100 & 61-81-94-100 & 57-65-67-66 \\
    \hline
    Joint EffSU2 Z-XY & Z & N1 k1 & 11 & 70 & 388[3] & 204[0] & 94-93-91-90 & 9 & 56 & 319[3] & 140[0] & 78-98-92-100 & 55-64-73-78 & 54-55-52-52 \\
    Joint EffSU2 Z-XY & Z & N4 k4 & 41 & 1093 & 1946[3] & 2815[0] & 87-92-90-93 & 33 & 869 & 1604[3] & 1828[0] & 87-99-100-100 & 71-94-100-100 & 62-79-97-97 \\
    \hline
    Joint EffSU2 Z-XY & ZZ & N1 k1 & 11 & 70 & 534[90] & 271[29] & 62-85-88-87 & 9 & 56 & 366[54] & 179[18] & 93-100-100-100 & 76-91-98-98 & 69-82-88-88 \\
    Joint EffSU2 Z-XY & ZZ & N4 k4 & 41 & 1093 & 2121[93] & 3013[117] & 62-79-76-86 & 33 & 869 & 1519[62] & 1971[71] & 90-100-100-100 & 72-94-99-96 & 68-87-96-92 \\
    \end{tabular}
    \end{ruledtabular}
\end{table*}

Circuit depths have been estimated by transpiling the circuits with IBM Qiskit~\cite{javadi-abhari_quantum_2024}, 
considering the Nighthawk r1 architecture and using the \texttt{generate\_preset\_pass\_manager} function 
with the \texttt{FakeNighthawk} backend and \texttt{optimization\_level=2} option,
and averaged over 100 realizations (with integer rounding).

\section{Circuit-resource scalings}
\label{app:resource-scalings}

\begin{table*}[t]
  \centering
  \caption{Resource scalings for every architecture and encoding
  combination used in this work. Here $d$ is the number of input features,
  $k$ the number of repeated register pairs, $N$ the number of separately
  executed circuits, and $r$ the data-reuploading count. Every input vector
  is augmented with a constant bias feature, so a register encodes $d+1$ values.}
  \label{tab:resource-scalings}
  \renewcommand{\arraystretch}{1.12}
  \setlength{\tabcolsep}{2.5pt}
  \fontsize{6.5pt}{7.5pt}\selectfont
  \begin{ruledtabular}
  \begin{tabular}{llcccc}
    Ansatz & Encoding & Qubits & Encoding + computation depth
      & Trainable parameters & Readout qubits \\
    \hline
    SWAP & Amp
      & $2k\lceil\log_2(d+1)\rceil+1$
      & $\mathcal O(d)+\mathcal O(k\log d)$
      & $Nk(d+1)+N+1$
      & $1$ \\
    Overlap & Amp
      & $k\lceil\log_2(d+1)\rceil$
      & $\mathcal O(d)+\mathcal O(d)$
      & $Nk(d+1)+N+1$
      & $k\lceil\log_2(d+1)\rceil$ \\
    VQC RealAmpl & Amp
      & $\lceil\log_2(d+1)\rceil$
      & $\mathcal O(d)+\mathcal O(\log d)$
      & $2\lceil\log_2(d+1)\rceil+2$
      & $\lceil\log_2(d+1)\rceil$ \\
    VQC EffSU2 & Amp
      & $\lceil\log_2(d+1)\rceil$
      & $\mathcal O(d)+\mathcal O(\log d)$
      & $4\lceil\log_2(d+1)\rceil+2$
      & $\lceil\log_2(d+1)\rceil$ \\
    Joint RealAmpl & Amp
      & $2k\lceil\log_2(d+1)\rceil+1$
      & $\mathcal O(d)+\mathcal O(k\log d)$
      & $Nk(d+1+4\lceil\log_2(d+1)\rceil)+N+1$
      & $1$ \\
    Joint EffSU2 & Amp
      & $2k\lceil\log_2(d+1)\rceil+1$
      & $\mathcal O(d)+\mathcal O(k\log d)$
      & $Nk(d+1+8\lceil\log_2(d+1)\rceil)+N+1$
      & $1$ \\
    Joint Z-XY & Amp
      & $2k\lceil\log_2(d+1)\rceil+1$
      & $\mathcal O(d)+\mathcal O(k\log d)$
      & $Nk(d+1+5\lceil\log_2(d+1)\rceil-2)+N+1$
      & $1$ \\
    Joint EffSU2 Z-XY & Amp
      & $2k\lceil\log_2(d+1)\rceil+1$
      & $\mathcal O(d)+\mathcal O(k\log d)$
      & $Nk(d+1+13\lceil\log_2(d+1)\rceil-2)+N+1$
      & $1$ \\
    \hline
    SWAP & Z
      & $2k(d+1)+1$
      & $\mathcal O(1)+\mathcal O(kd)$
      & $Nk(d+1)+N+1$
      & $1$ \\
    Overlap & Z
      & $k(d+1)$
      & $\mathcal O(1)+\mathcal O(1)$
      & $Nk(d+1)+N+1$
      & $k(d+1)$ \\
    VQC RealAmpl & Z
      & $d+1$
      & $\mathcal O(r)+\mathcal O(rd)$
      & $(r+1)(d+1)+2$
      & $d+1$ \\
    VQC EffSU2 & Z
      & $d+1$
      & $\mathcal O(r)+\mathcal O(rd)$
      & $2(r+1)(d+1)+2$
      & $d+1$ \\
    Joint RealAmpl & Z
      & $2k(d+1)+1$
      & $\mathcal O(1)+\mathcal O(kd)$
      & $5Nk(d+1)+N+1$
      & $1$ \\
    Joint EffSU2 & Z
      & $2k(d+1)+1$
      & $\mathcal O(1)+\mathcal O(kd)$
      & $9Nk(d+1)+N+1$
      & $1$ \\
    Joint Z-XY & Z
      & $2k(d+1)+1$
      & $\mathcal O(1)+\mathcal O(kd)$
      & $Nk(6(d+1)-2)+N+1$
      & $1$ \\
    Joint EffSU2 Z-XY & Z
      & $2k(d+1)+1$
      & $\mathcal O(1)+\mathcal O(kd)$
      & $Nk(14(d+1)-2)+N+1$
      & $1$ \\
    \hline
    SWAP & ZZ
      & $2k(d+1)+1$
      & $\mathcal O(d)+\mathcal O(kd)$
      & $Nk(d+1)+N+1$
      & $1$ \\
    Overlap & ZZ
      & $k(d+1)$
      & $\mathcal O(d)+\mathcal O(d)$
      & $Nk(d+1)+N+1$
      & $k(d+1)$ \\
    VQC RealAmpl & ZZ
      & $d+1$
      & $\mathcal O(rd)+\mathcal O(rd)$
      & $(r+1)(d+1)+2$
      & $d+1$ \\
    VQC EffSU2 & ZZ
      & $d+1$
      & $\mathcal O(rd)+\mathcal O(rd)$
      & $2(r+1)(d+1)+2$
      & $d+1$ \\
    Joint RealAmpl & ZZ
      & $2k(d+1)+1$
      & $\mathcal O(d)+\mathcal O(kd)$
      & $5Nk(d+1)+N+1$
      & $1$ \\
    Joint EffSU2 & ZZ
      & $2k(d+1)+1$
      & $\mathcal O(d)+\mathcal O(kd)$
      & $9Nk(d+1)+N+1$
      & $1$ \\
    Joint Z-XY & ZZ
      & $2k(d+1)+1$
      & $\mathcal O(d)+\mathcal O(kd)$
      & $Nk(6(d+1)-2)+N+1$
      & $1$ \\
    Joint EffSU2 Z-XY & ZZ
      & $2k(d+1)+1$
      & $\mathcal O(d)+\mathcal O(kd)$
      & $Nk(14(d+1)-2)+N+1$
      & $1$
  \end{tabular}
  \end{ruledtabular}
\end{table*}

In Table~\ref{tab:resource-scalings}, we summarize the resource scalings for the various architectures considered in this work,
including the number of qubits, the number of trainable parameters, the logical depth of the circuits and the number of measurement qubits.

The resource requirements depend on the number of features $d$, the number
of repeated register pairs $k$, the number of separately executed circuits
$N$, and, for the single-register VQCs, the data-reuploading count $r$.
All architectures are sized for $d+1$ values, since every input vector is augmented with a constant bias feature (Sec.~\ref{sec:experimental-setup}).
The qubit counts of Table~\ref{tab:all-results} also match this counting.
Standard uniformly
controlled-rotation constructions use $\mathcal O(2^n)$ elementary gates
to prepare an arbitrary $n$-qubit state
~\cite{mottonen_transformation_2005,plesch_quantumstate_2011}, hence the
amplitude-encoding preparation cost is $\mathcal O(d)$. The $Z$ feature
map has $\mathcal O(d)$ single-qubit gates, while the all-to-all $ZZ$
feature map has $\mathcal O(d^2)$ two-qubit gates and logical depth
$\mathcal O(d)$ when commuting interactions are parallelized.

The parameters $N$ and $k$ apply to the SWAP, direct-overlap, and joint
architectures. $N$ counts separately executed circuits and therefore does
not affect the depth of one circuit, while $k$ counts repeated register pairs.
The VQCs use neither $N$ nor $k$. For $Z$ and $ZZ$ encodings, $r$ counts
repeated encoding--ansatz blocks through data reuploading. For the
amplitude-encoded VQCs considered here, the non-parametric state-preparation
circuit is applied once before the variational circuit and is not
reuploaded. These circuits therefore use a single ansatz block, so
$r=1$.
The joint architectures use one ansatz repetition.

The table reports logical, parallelized depth for one circuit, 
so it does not depend on $N$. Encoding
and computation depths are added sequentially. The encoding blocks on the
$k$ register pairs, and the local ansatz blocks in the joint architectures,
are parallelized, so their contributions do not scale with $k$. The
direct-overlap circuit applies an encoding and its inverse sequentially on
each pair, so its computation depth has the same scaling as one additional
encoding and the $k$ pairs are executed in parallel. The full SWAP-based
architectures nevertheless include an ancilla-controlled
readout, so their controlled-SWAP gates share the ancilla and contribute
$\mathcal O(k\log d)$ for amplitude encoding or $\mathcal O(kd)$ for $Z$ and
$ZZ$ encoding. Thus $k$ appears in the computation-related depth term of the SWAP
and joint rows, but not in their encoding-related depth term. The VQC rows have
leading depth $\mathcal O(rd)$ for $Z$ and $ZZ$ encodings because encoding and
ansatz blocks are reuploaded $r$ times. For amplitude encoding, state
preparation contributes $\mathcal O(d)$ depth and the ansatz contributes
$\mathcal O(\log d)$ depth.
RealAmplitudes and EfficientSU2 have the same asymptotic depth, but
EfficientSU2 has twice the variational-layer depth at fixed $r$. The joint
Z-XY rows include one $Z$ layer and one $XY$ layer per aligned input--weight pair.

The parameter counts are exact for the parameterization used here.
Every SWAP-family row counts the $Nk$ weight vectors of
$d+1$ components of Eq.~\eqref{eq:swap-qnn-output} together with the $N$ 
classical coefficients $c_i$ and the bias $b$.
The joint architectures apply their ansatz after the two feature maps.
The joint entangling ansatz spans the $2\delta$ qubits of a register pair with a single repetition ($r=1$), so it contributes $(r+1)\cdot2\delta=4\delta$ parameters for RealAmplitudes and $2(r+1)\cdot2\delta=8\delta$ for EfficientSU2.
The joint Z-XY rows count two
single-qubit $Z$ angles per coordinate ($2\delta$), one $XY$ angle per coordinate ($\delta$), and the $2(\delta-1)$ intra-register $ZZ$ angles of the nearest-neighbor chains, giving $2\delta+\delta+2(\delta-1)=5\delta-2$ angles per register pair ($\delta=\lceil\log_2(d+1)\rceil$ for amplitude encoding and $\delta=d+1$ for the $Z$ and $ZZ$ encodings).
The VQC rows instead count rotation parameters together with the scale $\alpha$ and offset $\beta$ of Eq.~\eqref{eq:vqc-logit}.



















\bibliographystyle{apsrev4-2}
\bibliography{qml}

\end{document}